# Geometry-dependent intrinsic healing of scratches in polymers: a preliminary non-local continuum study

Sanhita Das

*Department of Civil and Infrastructure Engineering, Rishabh Centre for Clean Energy, Indian Institute of Technology Jodhpur*

## Abstract

In polymers, the time required for healing depends not only on material relaxation but also on the extent and geometry of damage, particularly when recovery involves the spatial transport and reorganisation of polymer chains. The present work investigates scratch healing using the geometric damage–healing framework of Das and Kumari (2026). A damage field fitted to the measured scratch modifies the material metric, and its Ricci curvature provides a measure of the damaged geometry. The healing equation, derived from a Ricci-based damage-resistive energy, combines local recovery, a damage-gradient contribution and spatial interaction through the Laplacian of the healing variable, and the healed state is read from the residual damage integrated over the depth of the scratch. Scratches in thermoplastic polyurethane, hydrogels, vitrimer coatings and dynamic PDMS vitrimer thin films are examined through their measured profiles, the fitted damage field, the calculated evolution of the scratch surface and the Ricci curvature of the evolving surface. A single healing length and timescale account for the dependence of hydrogel closure time on scratch width and for the width-dependent recovery of vitrimer thin films, which local models cannot reproduce; for the thin films, the diffusivity calibrated on one width predicts the recovery of the others. With one healing timescale per material, the recovered scratch area, which is the quantity represented directly by the healing variable, matches the experiments for the TPU scratch, the vitrimer coating, the three hydrogel widths and the wider thin-film scratches, over healing times from seconds to days. The temperature dependence follows from an Arrhenius healing timescale. On the scratch surface, the Ricci scalar separates into a contribution from the damage transition and a contribution proportional to the physical curvature, and the measured scratches recover fastest where the Ricci curvature is lowest, consistent with the analogy between the Ricci-based stress and a capillary pressure.

## 1. Introduction

Can a continuum model account for the effects of spatially distributed healing without explicitly resolving the underlying molecular processes? This question arises in the study of polymers, where intrinsic healing may involve diffusion, relaxation and reorganisation of polymer chains, while extrinsic healing involves the transport of healing agents into the damaged region. Although the mechanisms differ, the distance over which the healing species must move is influenced by the geometry of damage. The present study focuses on intrinsic recovery of surface scratches, as a first step towards understanding the significance of non-locality in healing.

The significance of non-locality in damage modelling is well established. Progressive damage and the accompanying strain softening lead to localisation of strains within a narrow but finite region. In a local continuum description, the loss of ellipticity and the absence of an internal length scale can result in localisation that depends on the spatial discretisation, which is otherwise a numerical parameter. Physically, damage evolves within a finite fracture process zone. Non-local damage theories were developed to account for this finite extent. The role of non-locality in healing, however, deserves separate consideration: the need for a spatial healing scale is physical, not merely a consequence of the numerical difficulties associated with localisation in damage mechanics.

In both intrinsic and extrinsic healing, the extent of damage influences the distance over which the healing species must be transported. Polymer chains must diffuse and relax across damaged interfaces, for example, before the material can recover. A wider damaged region can therefore take longer to heal than a narrow one even when the underlying material and ambient conditions are identical. The temporal scale of molecular relaxation and the spatial scale of transport are distinct quantities, both of which can influence the macroscopic recovery. Many pointwise descriptions of intrinsic healing introduce a material timescale without explicitly representing this spatial interaction. Such a description cannot, in general, predict the effect of damage geometry on healing using a common material timescale. Resolving the relevant molecular processes directly would require a submacroscopic description.

Experimental investigations of scratch healing in polymers have established the influence of both molecular relaxation and damage geometry on recovery. Hornat and Urban (2020) identified entropic recovery and surface-energy-driven flow as distinct healing mechanisms and related the latter to scratch curvature. Wang et al. (2022) demonstrated the dependence of hydrogel scratch closure on width, temperature and humidity, while Capets et al. (2024) investigated temperature-dependent scratch recovery in covalent adaptable coatings. More recently, Zarin et al. (2026) directly observed capillary flow driven by Laplace-pressure gradients during scratch healing in vitrimer films, with a recovery that depends strongly on scratch width. These studies highlight the importance of the spatial extent and morphology of damage in addition to the material relaxation timescale.

Several classes of models have been developed to describe the recovery of surface damage. The oldest treat a scratch as a perturbation of a free surface that relaxes under capillarity. Mullins (1959) analysed the flattening of a nearly plane surface by viscous flow, evaporation–condensation, volume diffusion and surface diffusion, each transport process giving a different dependence of the decay rate on the wavelength of the perturbation. Orchard (1963) obtained the corresponding levelling of a viscous layer, in which the decay time increases with the fourth power of the wavelength and decreases with the cube of the layer thickness. Thin-film equations of this type predict the self-similar levelling of stepped polymer films with a single capillary velocity (McGraw et al., 2012; Salez et al., 2012), and they underlie the interpretation of scratch healing in vitrimer films by Zarin et al. (2026). These descriptions predict the influence of geometry from measurable surface tension and viscosity, but they represent the free surface of a liquid-like layer and not the damaged material, its partial recovery or its mechanical state.

A second class describes the viscoelastic–viscoplastic recovery of the residual groove after scratching, relating it to the time- and temperature-dependent constitutive behaviour through finite element analysis (Gauthier and Schirrer, 2000; Aleksy et al., 2010); in this case recovery is the relaxation of stored deformation rather than the healing of broken chains. Molecular descriptions resolve the diffusion of chains across a damaged interface. The theory of Wool and O'Connor (1981) describes crack healing through the stages of surface rearrangement, surface approach, wetting, diffusion and randomisation, with reptation governing the recovery of strength, while molecular dynamics simulations follow the formation of entanglements across healing interfaces (Ge et al., 2014) and the penetration and recovery depths in simulated scratch tests (Brostow et al., 2004). These descriptions are confined to small length and time scales. At the continuum scale, continuum damage–healing mechanics introduces a healing variable alongside damage within a thermodynamic framework (Barbero et al., 2005; Voyiadjis et al., 2011; Darabi et al., 2012; Mergheim and Steinmann, 2013), and statistically based transient network theories relate healing to the kinetics of bond exchange in dynamic networks (Vernerey et al., 2017). These continuum models are, in general, local in the healing variable: they predict the recovery of stiffness or strength at a material point with a material timescale, and the influence of the shape and extent of the damaged region on the recovery history does not arise from them without additional prescriptions.

Representing the effects of arbitrary scratch morphology within a continuum damage–healing law therefore remains relatively unexplored. Predicting the evolution of scratch profiles and the interaction between neighbouring healing regions, without prescribing geometry-dependent material timescales or explicitly resolving molecular transport, is the question addressed here through a non-local constitutive description.

The geometric damage–healing framework developed by Das and Kumari (2026) provides a starting point for addressing this question. In their earlier idealised one-dimensional calculation, damage was prescribed as an exponentially decaying field across a hypothetical crack. The initial width of this field was varied while the healing timescale was held fixed. The extent of recovery at a given time decreased as the initial damage width increased. Thus, the earlier analysis demonstrated how the spatial extent of distributed damage can influence healing without introducing a separate material timescale for each width. The present work builds on that observation by considering the actual shapes of experimentally measured scratches, rather than repeating the idealised calculation.

Scratches, superficial damage and dents provide a suitable starting point for investigating the influence of geometry on healing. A scratch profile can be interpreted as a damage-induced geometry, with the measured surface defining the initial distribution of a spatially distributed damage field. The question is whether the previously developed non-local evolution law can predict the evolving scratch profiles and the corresponding area, depth or width recovery, without resolving the individual molecular events. Four experimental examples, involving thermoplastic polyurethane, hydrogels, vitrimer coatings and dynamic PDMS vitrimer thin films, are considered. The comparisons are preliminary assessments of the model for these surface-damage geometries under isothermal and temperature-dependent conditions.

Each example is presented in the same sequence: the measured profiles, the damage field fitted to the initial scratch, the calculated evolution of the scratch surface, its comparison with experiment, the Ricci curvature of the evolving surface and its relation to the local rate of healing. The parameters and the relation between curvature and recovery are compared across the examples in Section 7.

## 2. Geometric description of damage and healing

A scratch or dent is regarded as a geometry induced by damage. When the material is damaged, polymer chains are broken and the original Euclidean material manifold is replaced by a manifold equipped with a modified metric. Denoting the reference metric by $\mathbf{G}$, the damage and healing variables by $D$ and $h$, respectively, and the residual damage by $q$, the damaged–healed metric is

$$q = D(1-h), \boldsymbol{G}_{dh} = (1-q)\boldsymbol{G} \tag{1}$$

Here, $D$ is the ratio of the damaged area to the original intact area, while $h$ represents the fraction of the damaged area that has healed. These are the physical definitions of the variables in the sense of continuum damage mechanics. For $q < 1$, the scaled metric defines a Riemannian manifold. The modification of the metric enables the macroscopic kinematic quantities, including strain, area and volume measures, to be recalculated so that the area measure reflects these definitions of damage and healing.

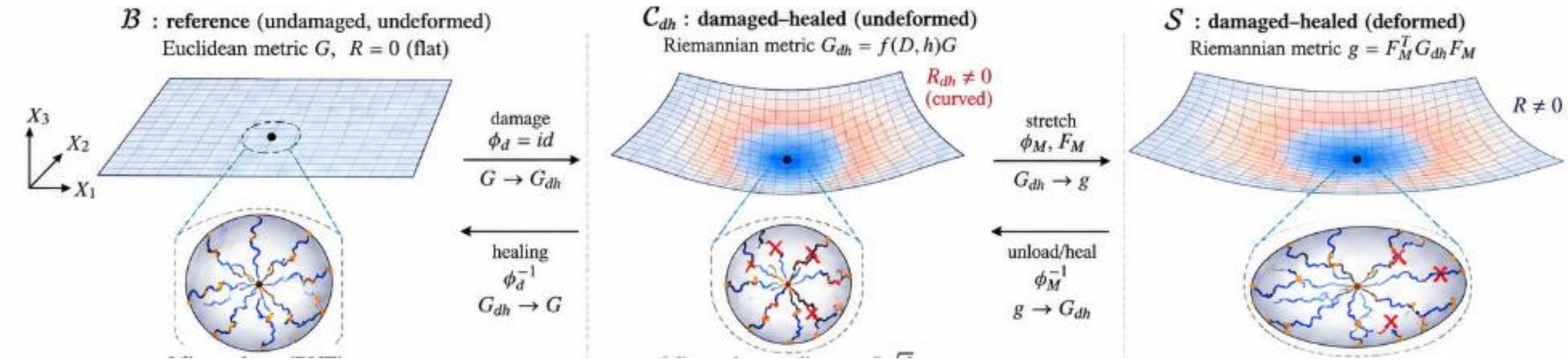

**Figure 1.** Reference, damaged–healed and mechanically deformed configurations in the geometric description.

The damage-associated strain, which supplements the purely mechanical strain, is determined using the microsphere construction of Miehe et al. (2004), now evaluated with respect to the damaged metric. The three configurations in the schematic distinguish the reference material, the damaged–healed but mechanically undeformed material, and the mechanically deformed material. This distinction enables the geometrical effects of damage and healing to be treated separately from the effects of mechanical deformation.

## 2.1. Ricci curvature and the governing equation

The fundamental theorem of Riemannian geometry establishes the existence of a unique torsion-free, metric-compatible Levi-Civita connection. Its connection coefficients are used to determine the Ricci curvature associated with the damaged material. The Ricci scalar of the three-dimensional conformally scaled metric in Eq. (1) can be expressed in terms of the residual damage as

$$R_{dh} = \frac{2\Delta q}{(1-q)^2} + \frac{3\nabla q \cdot \nabla q}{2(1-q)^3} \tag{2}$$

Writing $f = 1 - D(1 - h)$, the same expression, expanded in terms of the damage and healing fields, is

$$R_{dh} = \frac{2f\left((1-h)\Delta D - D\Delta h\right) + \frac{3}{2}\left((1-h)^2 \nabla D \cdot \nabla D + D^2 \nabla h \cdot \nabla h\right) - (4-q)\nabla D \cdot \nabla h}{f^3} \tag{3}$$

Although the physical curvature of a scratch surface is mathematically different from the Ricci curvature of the damaged material manifold, the latter provides a geometric measure through which the energy associated with the creation of damage can be characterised. This is the motivation for using the Ricci scalar in the damage-resistive energy. In the constitutive framework of Das and Kumari (2026), this energy leads to evolution equations for the internal variables. For a prescribed surface damage profile, the healing equation of Das and Kumari (2026, Eq. 55) is

$$\tau_h \dot{h} = \frac{2}{\sqrt{3}} D^2 (1-h) + \frac{\sqrt{3}}{2} {l_R}^2 (1-h)(\nabla D \cdot \nabla D) + \frac{\sqrt{3}}{2} {l_R}^2 D^2 \Delta h \tag{4}$$

There are two characteristic quantities in this equation: the healing timescale $\tau_{\mathrm{h}}$ and the diffusive length scale $l_{\mathrm{R}}$. The timescale depends on the relaxation process responsible for healing, whether that process involves diffusion of polymer chains or transport of healing agents. It is related to the mobility of the healing species and, consequently, to their structural relaxation timescale. The latter is temperature dependent. The length scale governs the spatial contribution to healing. Since the healing variable describes the filling of the damaged volume by the diffusing species, the two quantities combine into an effective diffusivity of the filling,

$$\kappa = \frac{\sqrt{3}}{2} \frac{{l_R}^2}{\tau_h} \tag{5}$$

which multiplies both spatial terms of Eq. (4). The first term in Eq. (4) accounts for local recovery. For a fixed damage field and in the absence of the two non-local terms, the evolution is exponential and the rate depends on the damage at the material point. The second term introduces the influence of the damage gradient across the scratch interface. It promotes recovery in regions of high gradients and its contribution decreases as healing progresses because of the factor $1 - h$. The third term, involving the Laplacian of the healing variable, couples healing at neighbouring material points. Together, these two spatial contributions allow the slope and shape of the scratch to influence the recovery rate. A scratch with steep walls can therefore exhibit a different recovery history from a broad, gently varying scratch. The relation between these terms and the Ricci scalar itself is examined in Section 2.3.

## 2.2. Numerical implementation

For the scratch-healing calculations, the initial damage field $D$ is prescribed from the measured geometry and held fixed during recovery, with $h = 0$ initially. Equation (4) is solved over two-dimensional cross-sections of the experimental scratches by finite differences, with implicit time integration and zero-flux conditions for $h$ on all boundaries. As in Das and Kumari (2026), the healed state is read from the degradation function $1 - D(1 - h)$ rather than from a threshold value of the damage. Because $h$ represents the fraction of the damaged volume that has been filled, the unfilled depth of the scratch at a position $x$ is the residual damage integrated over the depth,

$$d(x,t) = \int q(x,z,t)\, dz \tag{6}$$

measured relative to the flat surface far from the scratch. The width, depth or cross-sectional area obtained from Eq. (6) is compared directly with the corresponding experimental measurement, so that no threshold or level-set parameter is required. For films whose thickness is much smaller than the scratch width, the integral in Eq. (6) reduces to a column description given in Section 6. The local comparison retains only the first term of Eq. (4), with its own timescale. Temperature enters through the characteristic healing timescale. For further details of the framework, Das and Kumari (2026) should be referred.

## 2.3. Ricci-based driving force

The healing equation follows from the microforce balance with the damage-resistive energy of Das and Kumari (2026), $\psi_{\mathrm{R}} = MD^2(1 - h)^2 + ½Ml_{\mathrm{R}}^2 \det(\mathbf{G}_{\mathrm{dh}})^{1/3} R_{\mathrm{dh}}$. In its expanded form, which retains the gradient contributions,

$$\psi_R = \frac{M}{\sqrt{3}} D^2 (1-h)^2 + \frac{3M}{4\sqrt{3}} {l_R}^2 \left( (1-h)^2 \nabla D \cdot \nabla D + D^2 \nabla h \cdot \nabla h \right) \tag{7}$$

the variation with respect to $h$ gives the three terms of Eq. (4); the divergence of the gradient term also produces $2D\nabla D \cdot \nabla h$, which is omitted from Eq. (4) for the reason given below. When the Ricci term is kept without expansion, its variational derivative with respect to the residual damage is

$$\frac{\delta}{\delta q} \int \frac{M {l_R}^2}{2} (1-q) R_{dh}\, dV = \frac{M {l_R}^2}{4} \left( R_{dh} + \frac{\nabla q \cdot \nabla q}{2(1-q)^3} \right) \tag{8}$$

The local driving force is therefore the local Ricci scalar together with a non-negative gradient contribution: the energy penalty, and the driving force derived from it, are largest where the Ricci curvature is largest. The identity $(1 - q)R_{\mathrm{dh}} = \nabla\cdot(2\nabla q/(1 - q)) - \nabla q\cdot\nabla q/(2(1 - q)^2)$ shows that the term $2\Delta q/(1 - q)$ of Eq. (2) does not reduce to a boundary contribution and is of the same order as the gradient terms, so that Eq. (7) is regarded as a constitutive choice that retains the positive gradient contributions.

The term $\sqrt{3}l_{\mathrm{R}}^2 D\nabla D\cdot\nabla h$, which arises from writing the spatial term in the divergence form $\nabla\cdot(D^2\nabla h)$, is omitted from Eq. (4). This term is non-zero only where the damage and healing gradients are both considerable, that is, in the transition band at the scratch edges once healing has become non-uniform across it. It then redistributes healing from the healed core towards the lagging edges, so that the final stage of healing is hastened and the scratch surface is flattened sooner. Retaining it leaves the TPU recovery practically unchanged, but closes the vitrimer coating and the narrow thin-film scratch faster than measured, and shortens the hydrogel closure times by a factor of about 1.7. Since none of the experiments shows this late acceleration, the term is not retained.

## 2.4. Ricci scalar on the scratch surface

The damage field is fitted to a measured scratch by a smooth transition of width $s$ across the scratch surface at depth $p_0(x)$:

$$D(x, z) = \frac{1}{1 + \exp\left(\frac{z - p_0(x)}{s}\right)} \tag{9}$$

At $z = p_0(x)$ the damage is equal to one half, so that the depth integral of the initial damage reproduces the measured profile and Eq. (6) gives the initial scratch exactly. On this surface, the Ricci scalar follows directly from Eq. (2):

$$R_{dh} = \frac{3\left(1 + p_0'^2\right)}{4s^2} + \frac{2p_0''}{s} \tag{10}$$

The first contribution, $3/(4s^2)$, is present even where the scratch surface is flat; it measures the curvature of the damaged manifold across the transition band, not that of the surface. The slope contribution arises because the transition in Eq. (9) is measured vertically, so that a steep but straight wall has a thinner transition normal to the surface. When the transition is measured along the normal to the surface, the slope contribution disappears and

$$R_{dh} = \frac{3}{4s^2} - \frac{2\kappa}{s} \tag{11}$$

where $\kappa$ is the physical curvature of the scratch surface, positive in a trough. The excess $R_{\mathrm{dh}} - 3/(4s^2)$ is then zero where the surface is flat, negative in troughs and positive at convex edges. In the following sections, the Ricci curvature of the measured and calculated scratch surfaces is evaluated at successive times with Eq. (11) and presented as the scaled excess $s(R_{\mathrm{dh}} - 3/(4s^2)) = -2\kappa$, which does not depend on the transition width. The profiles are smoothed over a length comparable to the lateral resolution of the measurements before differentiation. Since Eq. (4) depends on $|\nabla D|^2$, the slope contribution of Eq. (10) also promotes healing on steep walls in the calculations.

The Ricci scalar on the surface thereby links the present framework to the surface-energy interpretation of scratch healing. Hornat and Urban (2020) related the local driving stress to the surface tension and the physical curvature of the scratch surface:

$$\sigma_{st} = \gamma\kappa_s \tag{12}$$

The geometric analogy in the present framework is written as

$$\sigma_{st} = M \, l_R \, R_{dh} \tag{13}$$

Here, $\gamma$ is the surface energy per unit area, $\kappa_s$ is the physical surface curvature and $M$ is a surface-tension-like material quantity. The two expressions are analogous, not an identification of physical surface curvature with Ricci curvature; by Eq. (11), however, the curvature-dependent part of the Ricci scalar on the surface is proportional to the physical curvature. The energy penalty associated with creating damaged geometry also suggests a connection with the energetic interpretation of fracture introduced by Griffith (1921), rather than a direct equality between $M$ and fracture energy.

## 3. Intrinsic healing of a scratch in TPU

### 3.1. Experimental profiles

The first example concerns the healing of a scratch in a thin thermoplastic polyurethane (TPU) specimen studied by Hornat and Urban (2020). Their profilometric measurements provide cross-sections of the evolving scratch at different times, rather than simply a visual estimate of its closure. The digitised profiles at 0, 6 and 18 days are shown in Figure 2. The scratch is approximately 6.6 µm deep and 20 µm wide at the surface, with walls that steepen towards a narrow bottom. Its maximum depth decreases to 5.1 µm at 6 days and 3.3 µm at 18 days, while its width at the surface hardly changes: the bottom of the scratch recovers faster than its upper walls.

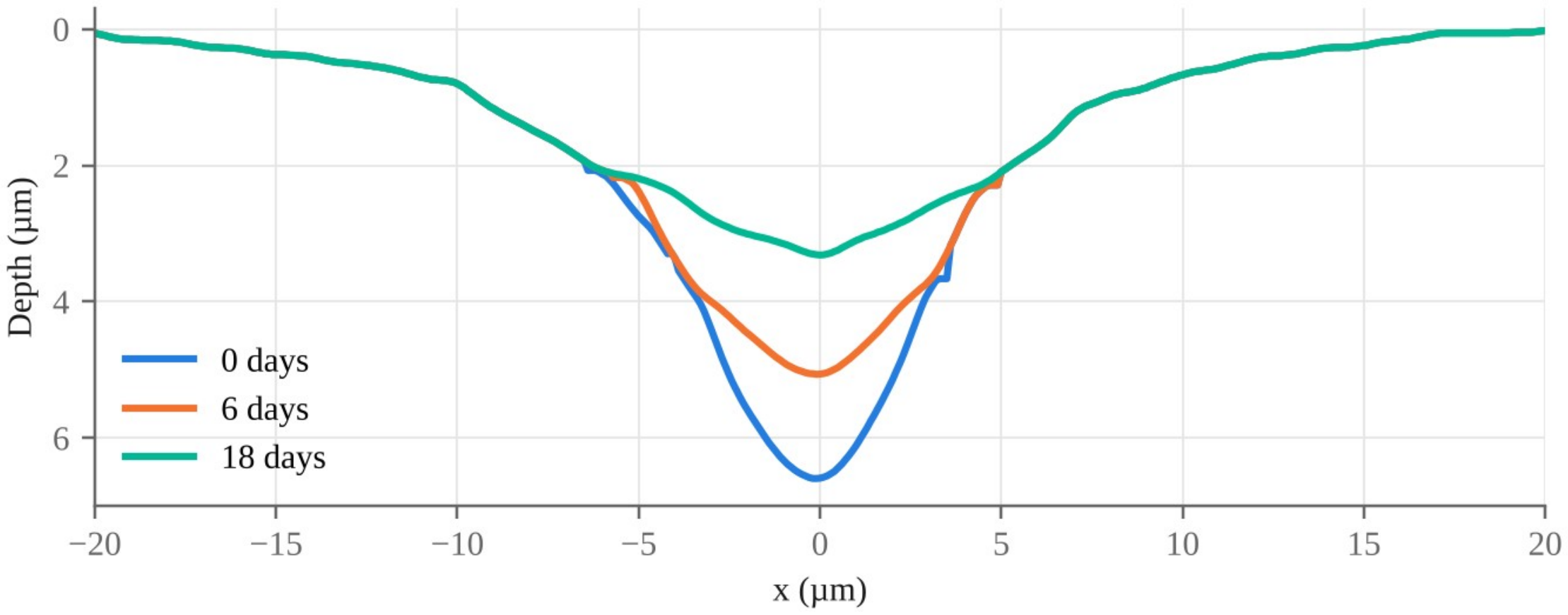

**Figure 2.** Digitised profilometric cross-sections of the TPU scratch at 0, 6 and 18 days.

### 3.2. Fitted damage surface

The initial damage follows Eq. (9), with $p_0(x)$ given by the measured initial profile and $s = 0.2$ µm. The fitted field is shown in Figure 3: the material above the measured surface is fully damaged and the material below it intact, with a transition of 0.2 µm across the surface. By construction, the depth integral of this field reproduces the measured initial profile.

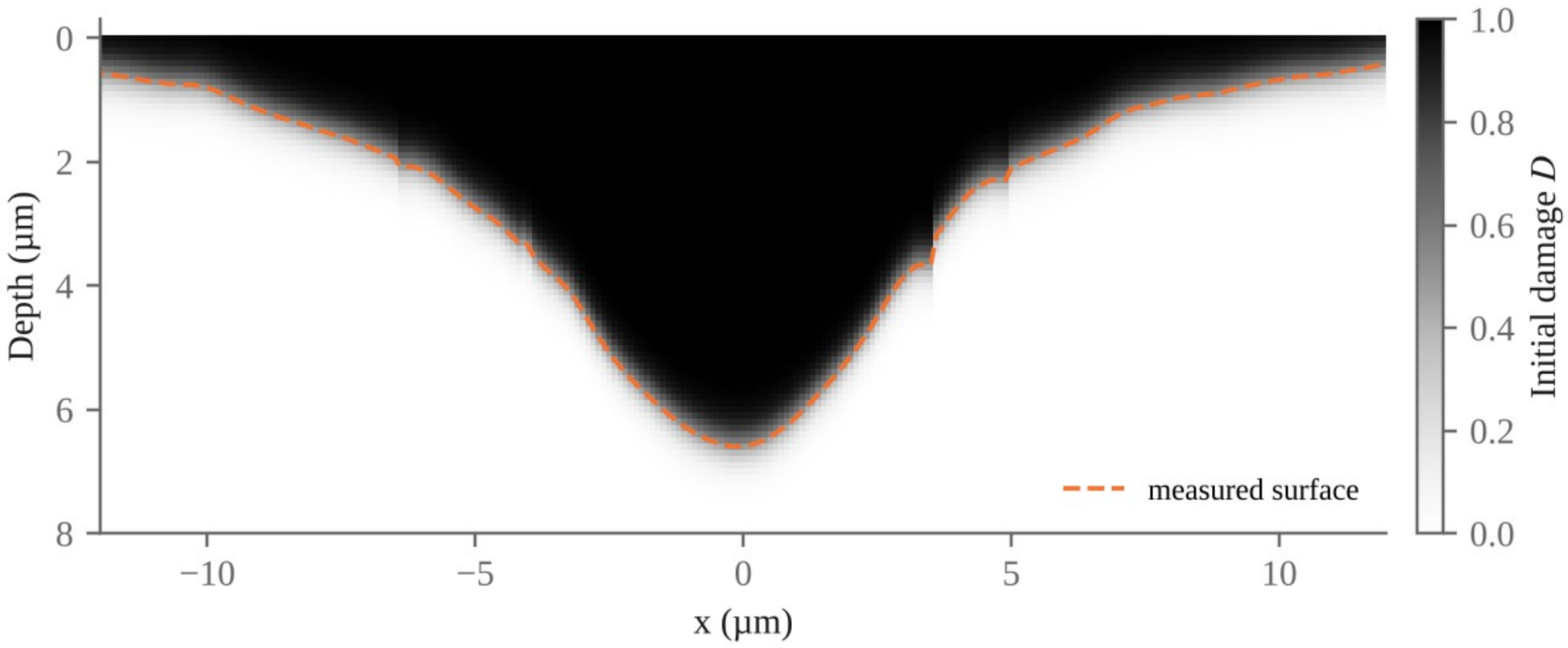

**Figure 3.** Initial damage field fitted to the TPU scratch, Eq. (9) with $s$ = 0.2 µm; dashed: measured surface.

### 3.3. Progressive scratch surfaces

Equation (4) is solved with $\tau_{\mathrm{h}}$ = 54.5 days and $l_{\mathrm{R}}$ = 1 µm, and the scratch surface is obtained from Eq. (6). The calculated surfaces at intervals of three days are shown in Figure 4. The maximum depth decreases from 6.4 µm to 5.6 µm at 6 days and 4.4 µm at 18 days. The scratch becomes shallower without a marked change of shape: the reduction of depth is nearly uniform across the damaged region, and the walls and the bottom move together.

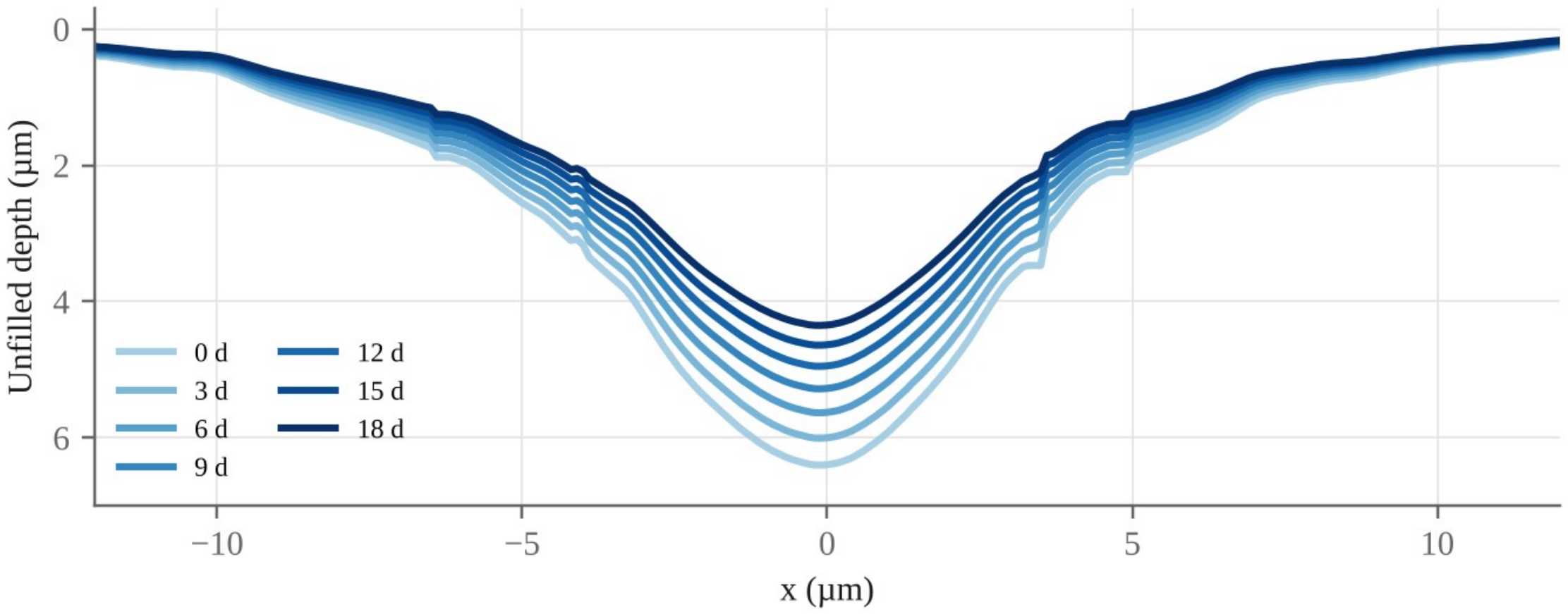

**Figure 4.** Calculated scratch surfaces from Eq. (6) at intervals of three days.

### 3.4. Comparison with experiment

The calculated and measured profiles, and the recovery of the cross-sectional area within $|x| \leq$ 10 µm, are compared in Figure 5. The calculated area recovery is 12.8 % at 6 days and 33.7 % at 18 days, compared with 12.2 % and 31.4 % obtained from the measured profiles. A local calculation, retaining only the first term of Eq. (4) and calibrated with its own timescale of 52.1 days, gives 11.9 % and 31.5 %. The calculated maximum depth (5.6 and 4.4 µm) exceeds the measured one (5.1 and 3.3 µm), while the calculated upper walls are shallower than the measured ones.

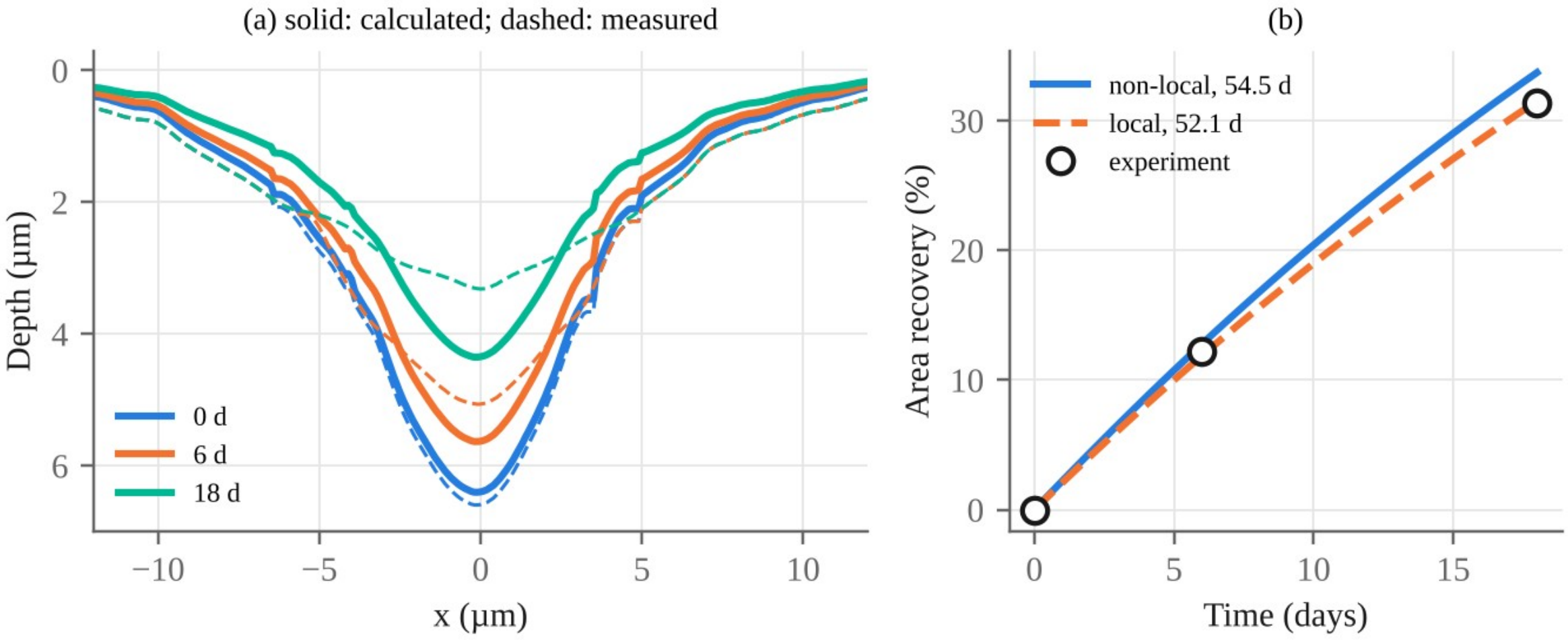

**Figure 5.** (a) Calculated (solid) and measured (dashed) TPU profiles at 0, 6 and 18 days; (b) area recovery from the non-local model, the local model with its own timescale and the experiment.

### 3.5. Observations

The overall recovery of the TPU scratch is reproduced with a single timescale. Since this scratch is much wider and deeper than $l_{\mathrm{R}}$, its recovery is governed mainly by the local term, and a local law with a timescale of 52.1 days gives a similar recovery. The calculated depth decreases nearly uniformly across the scratch, while the measured scratch fills preferentially at its bottom, where the Ricci curvature is lowest (Section 3.7).

### 3.6. Ricci curvature profiles

The Ricci curvature of the measured and calculated surfaces is shown in Figure 6. On the measured surface, the excess is strongly negative at the bottom of the scratch, where the surface is concave, and positive at the convex shoulders at $x \approx \pm 4.5$ µm. The minimum of $s(R_{\mathrm{dh}} - 3/(4s^2))$ rises from $-1.41\ \mathrm{µm}^{-1}$ to $-0.90\ \mathrm{µm}^{-1}$ at 6 days and $-0.65\ \mathrm{µm}^{-1}$ at 18 days, so that the concentration of curvature at the bottom decreases as the scratch heals. On the calculated surface, the distribution changes little: the minimum rises only from $-1.41\ \mathrm{µm}^{-1}$ to $-1.13\ \mathrm{µm}^{-1}$ over 18 days, and the positions and magnitudes of the other features are retained.

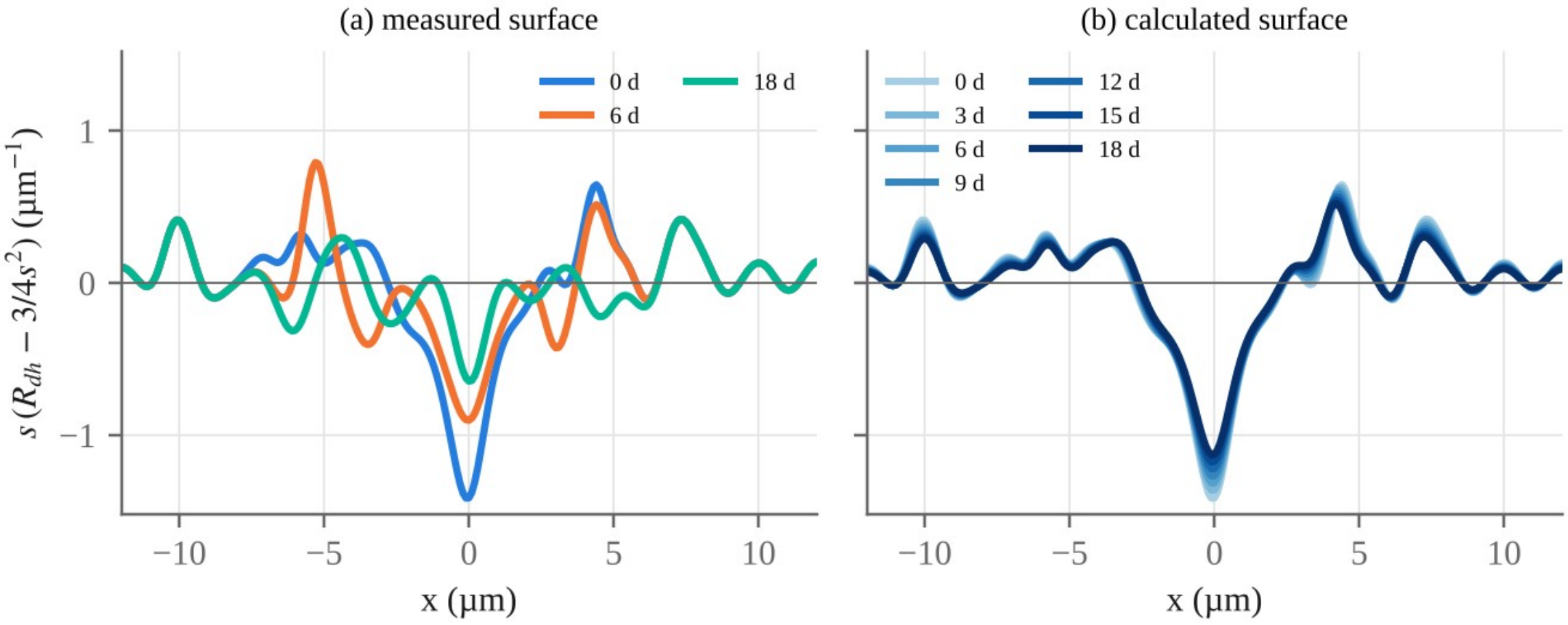

**Figure 6.** Scaled excess Ricci scalar $s(R_{\mathrm{dh}} - 3/(4s^2)) = -2\kappa$ on (a) the measured TPU surface at 0, 6 and 18 days and (b) the calculated surface at intervals of three days.

### 3.7. Influence of the Ricci curvature on the healing rate

Over the first 6 days, the measured local recovery of depth is 21 % on average where the initial excess Ricci scalar is negative and 4 % where it is positive, and the rank correlation between the local recovery and the initial excess is −0.94. The measured scratch therefore heals fastest where the Ricci curvature is lowest, in its trough, and slowest at the convex shoulders, which is the behaviour of a capillary pressure (Eqs. 12 and 13). In the calculation, the local recovery is 12.5 % in the concave and 13.0 % in the convex regions, with a correlation of +0.45, since the local healing rate is set by the damage, which is uniform within the scratch.

## 4. Influence of scratch width and temperature in hydrogels

### 4.1. Experimental observations

The second example concerns the experiments of Wang et al. (2022), in which finite-width cuts were introduced with a razor blade into a hydrogel film adhered to a glass substrate. The cuts extend through the thickness of the film to the glass. The closure of the cuts was followed by optical microscopy rather than by profilometry: cuts of initial width 180, 270 and 360 µm were reported to close after 3, 5 and 12 h at 30 °C, and the closure times at other temperatures are shown in Figure 11. Unlike the shallow TPU scratch, the recovery involves the gap between two walls of a deep cut, and the comparison is made in terms of the closure time.

### 4.2. Fitted damage surface

The initial damage is constructed using a blade profile. For a width $w(z)$ at depth $z$, the walls are located at $X = \pm w(z)/2$, the width decreasing by 10 % from the surface to the glass, and the damage follows Eq. (9) in the distance from the wall with $s = 1.2$ µm. The cross-section of the 270 µm cut and the surface damage for the three widths are shown in Figure 7.

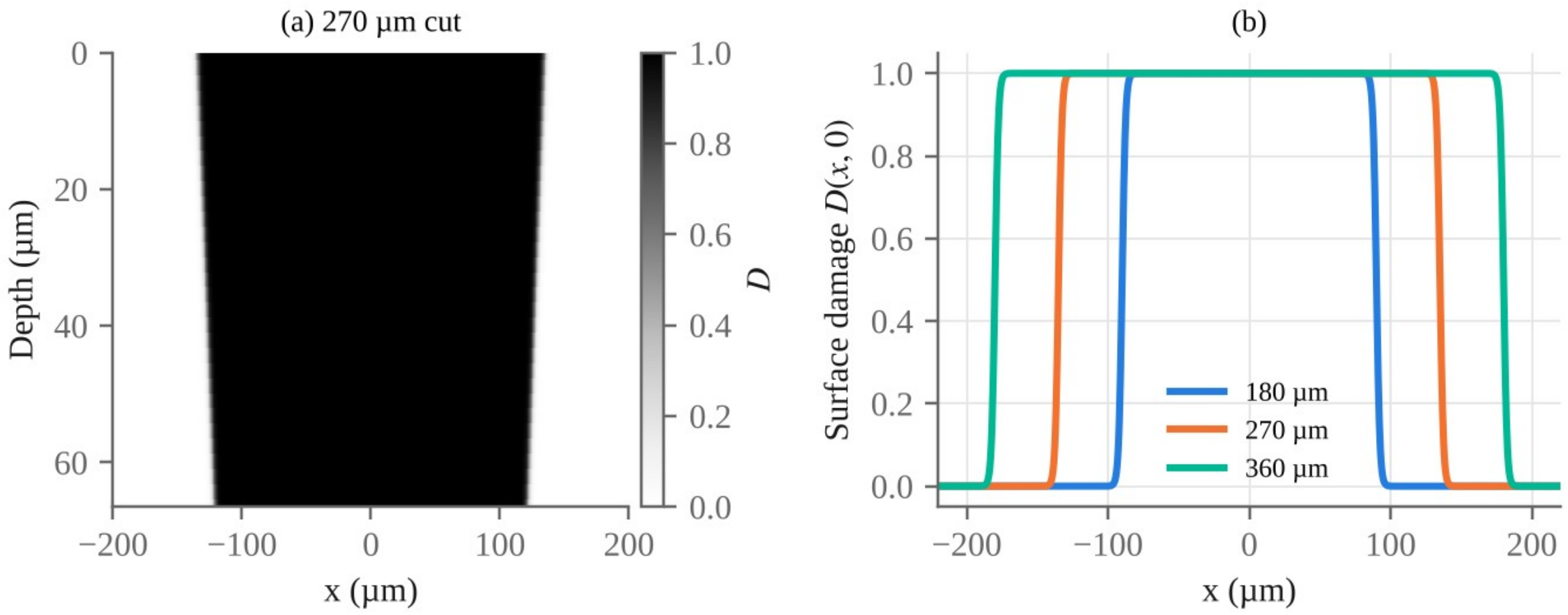

**Figure 7.** (a) Initial damage in the cross-section of the 270 µm hydrogel cut; (b) initial surface damage for the three widths.

### 4.3. Progressive scratch surfaces

Equation (4) is solved with $\tau_h = 59.8$ h and $l_R = 800$ µm for the three widths. The calculated surfaces of the 270 µm cut are shown in Figure 8. Within the first half hour, the steep walls of the cut are rounded into a bowl, whose depth decreases from 66.5 µm to 43.7 µm at 0.5 h, 22.7 µm at 1 h, 6.4 µm at 2 h and 1.0 µm at 4 h. The remaining surface width is the integral of the residual damage across the surface, $W(t) = \int q(x, 0, t)\, \mathrm{d}x$. As this quantity decreases continuously, a cut is regarded as closed when $W$ falls below 2 µm, which is of the order of the optical resolution of the closure observations. The width histories of the three cuts are shown in Figure 9: the time required for closure increases with the initial width.

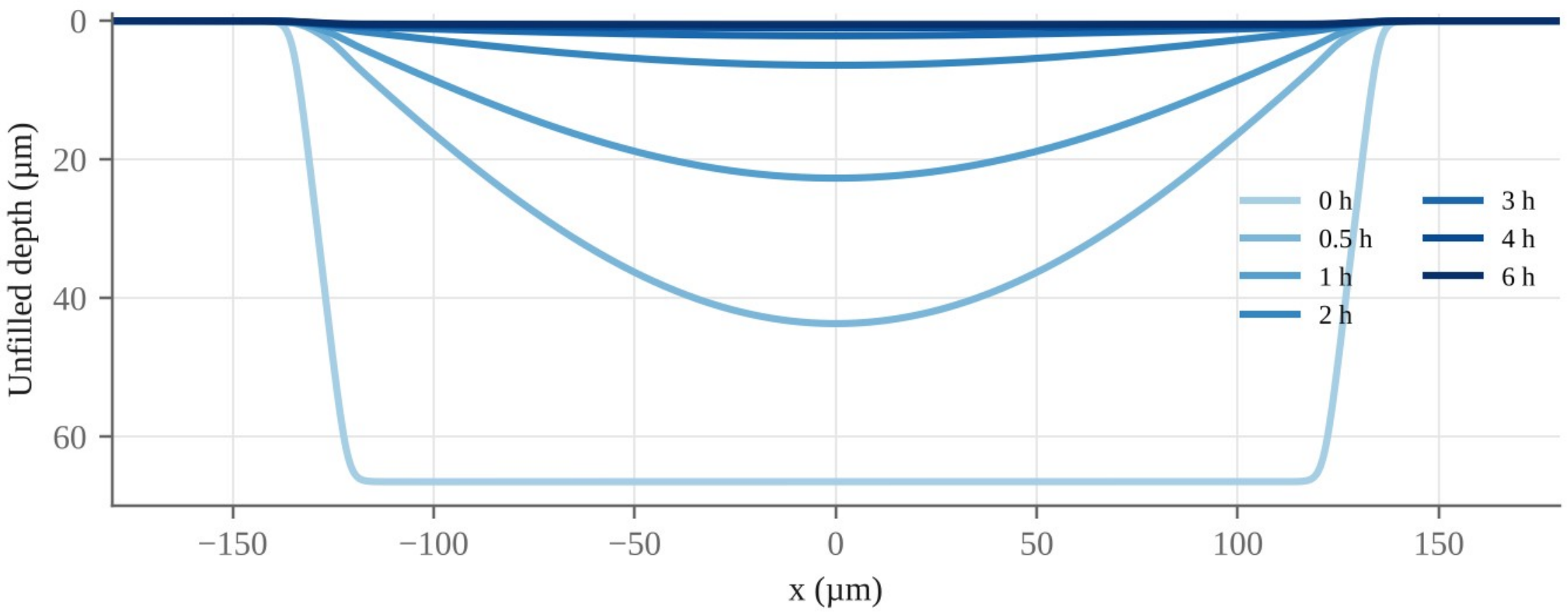

**Figure 8.** Calculated surfaces of the 270 µm hydrogel cut at 30 °C.

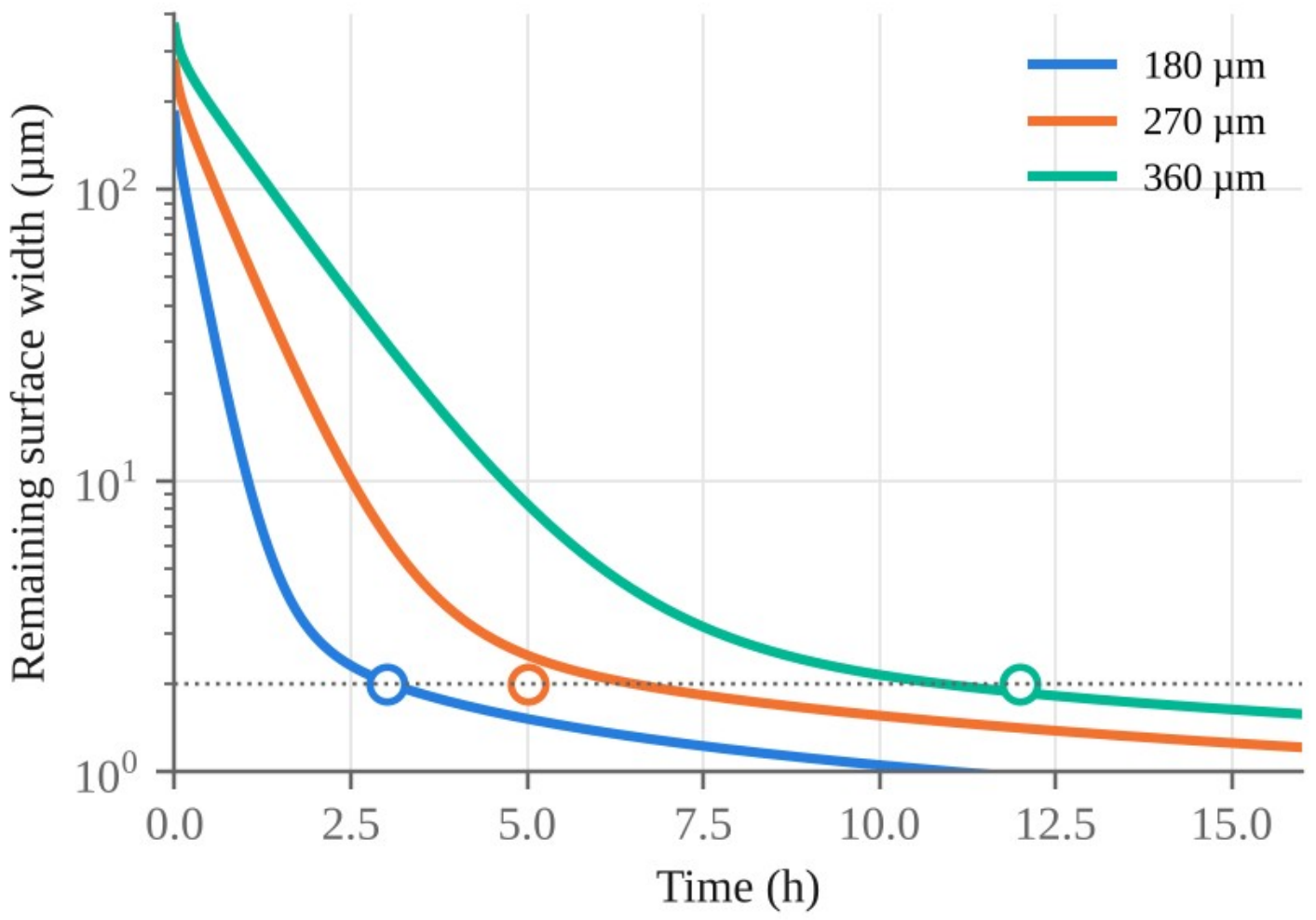

**Figure 9.** Calculated remaining surface width of the three cuts at 30 °C, with experimental closure times shown by open circles at the 2 µm closure level (dotted).

### 4.4. Comparison with experiment

The measured and calculated closure times at 30 °C are compared in Table 1. A single characteristic healing time and a single healing length are used for the three geometries, rather than prescribing a different time for each width. The local calculation is performed with its own fitted timescale of approximately 1.1 h (Figure 10). Even with this separate calibration, it gives practically the same closure time for the three widths, between 5.3 and 5.9 h.

**Table 1.** Experimental and numerical closure times of the hydrogel cuts at 30 °C.

| Initial width (µm) | Experiment (h) | Non-local model (h) | Local model (h) |
|---|---|---|---|
| 180 | 3 | 3.09 | 5.34 |
| 270 | 5 | 6.54 | 5.66 |
| 360 | 12 | 10.94 | 5.90 |

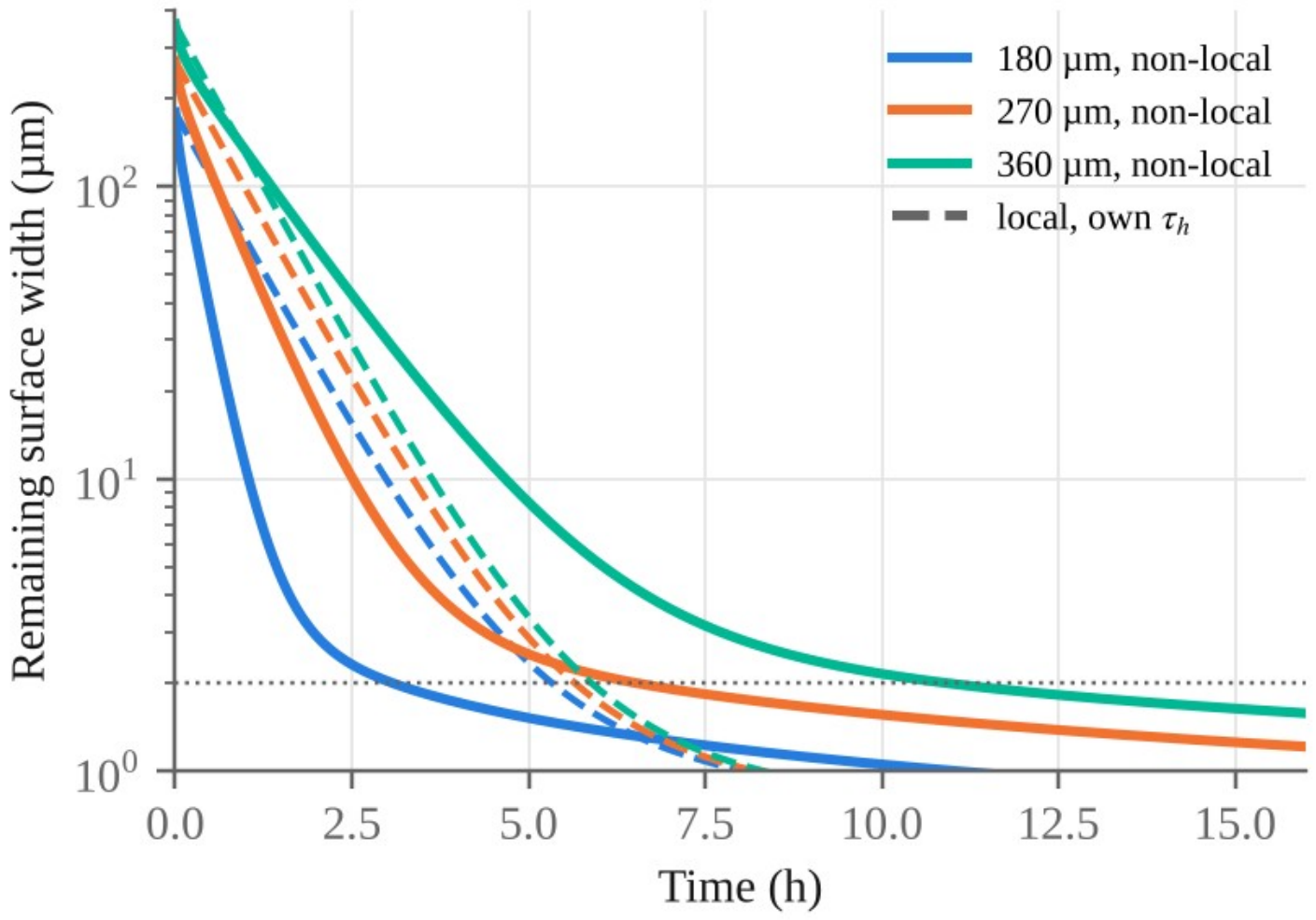

**Figure 10.** Comparison of the non-local and independently calibrated local width histories.

The effect of temperature is introduced through the characteristic healing timescale, using the Arrhenius form

$$\tau_h(T) = \tau_h(T_{ref}) \exp\left(\frac{E_a}{R_g}\left(\frac{1}{T} - \frac{1}{T_{ref}}\right)\right) \tag{14}$$

where $E_a$ is the activation energy, $R_g$ is the gas constant, and $T$ and $T_{ref}$ are absolute temperatures. Since every term of Eq. (4) is divided by $\tau_h$, the closure times at other temperatures follow from those at the reference temperature of 30 °C by the ratio of the timescales. With $E_a$ = 92.6 kJ/mol, the calculated closure times decrease with increasing temperature for each of the three widths (Figure 11), with a dependence on both width and temperature similar to that of the experiments.

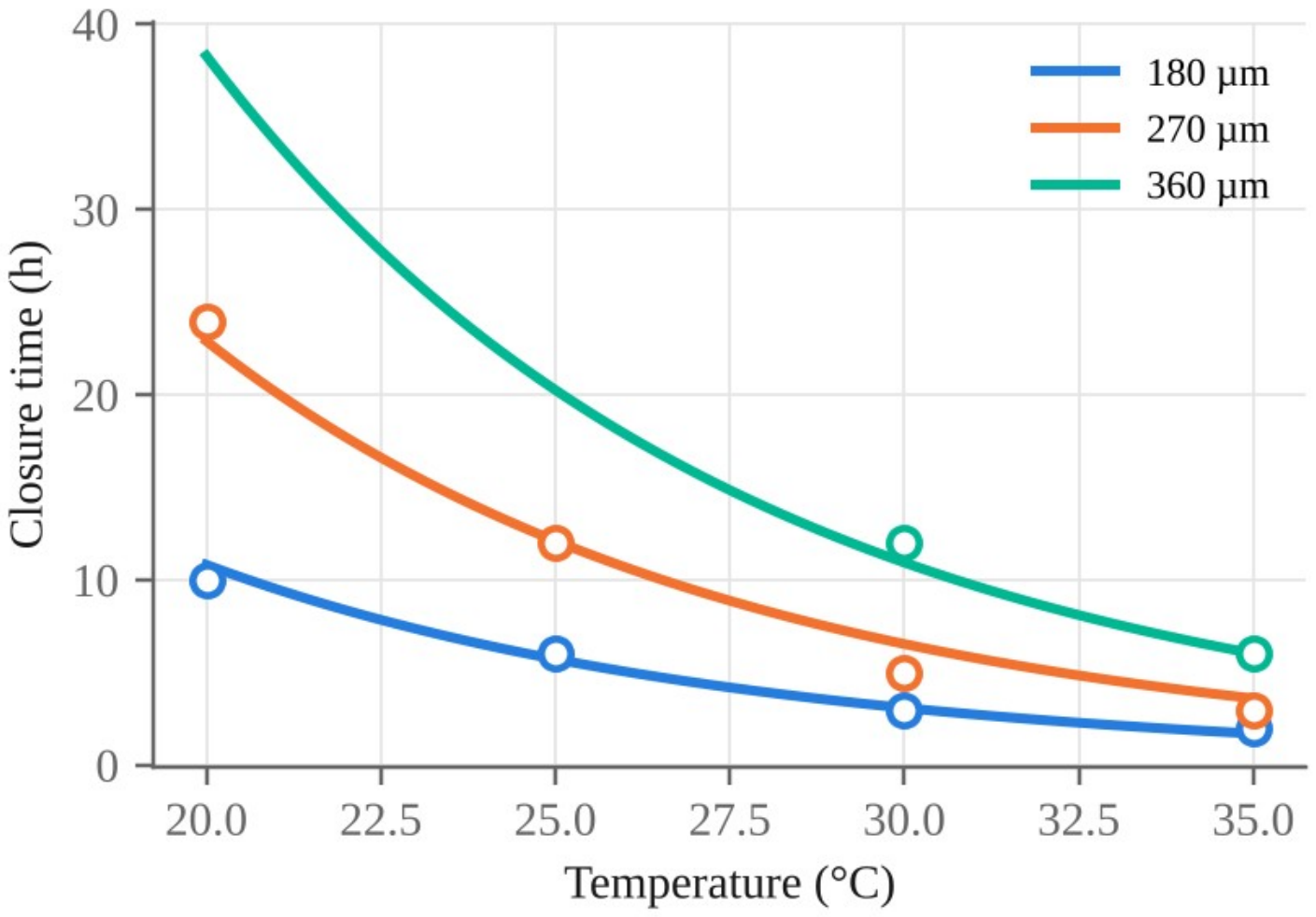

**Figure 11.** Calculated and experimental closure times as functions of temperature for the three initial widths.

### 4.5. Observations

The width dependence of the closure time is reproduced with two parameters, whereas a local law could reproduce it only by prescribing a timescale that varies with the initial width, so that the geometrical dependence would have to be introduced as an external constitutive prescription. In the non-local description, the dependence arises through the spatial terms in the evolution equation itself: the healing must spread over a larger distance between the walls of a wider cut. The healing mechanism described by Wang et al. involves diffusion of polymer molecules from both sides of the cut, and the calculated two-sided filling represents this recovery at the continuum scale.

### 4.6. Ricci curvature profiles

The Ricci curvature of the calculated surface of the 270 µm cut is shown in Figure 12. Initially, the excess is concentrated at the corners of the cut, positive at its upper edges and negative at its bottom corners, and is zero on the flat bottom and on the surrounding surface. Within half an hour the corners are rounded, the values at the edges fall to below 0.08 $µm^{-1}$, and a weak negative excess appears across the bowl. As the cut fills, both decrease and the distribution becomes uniform.

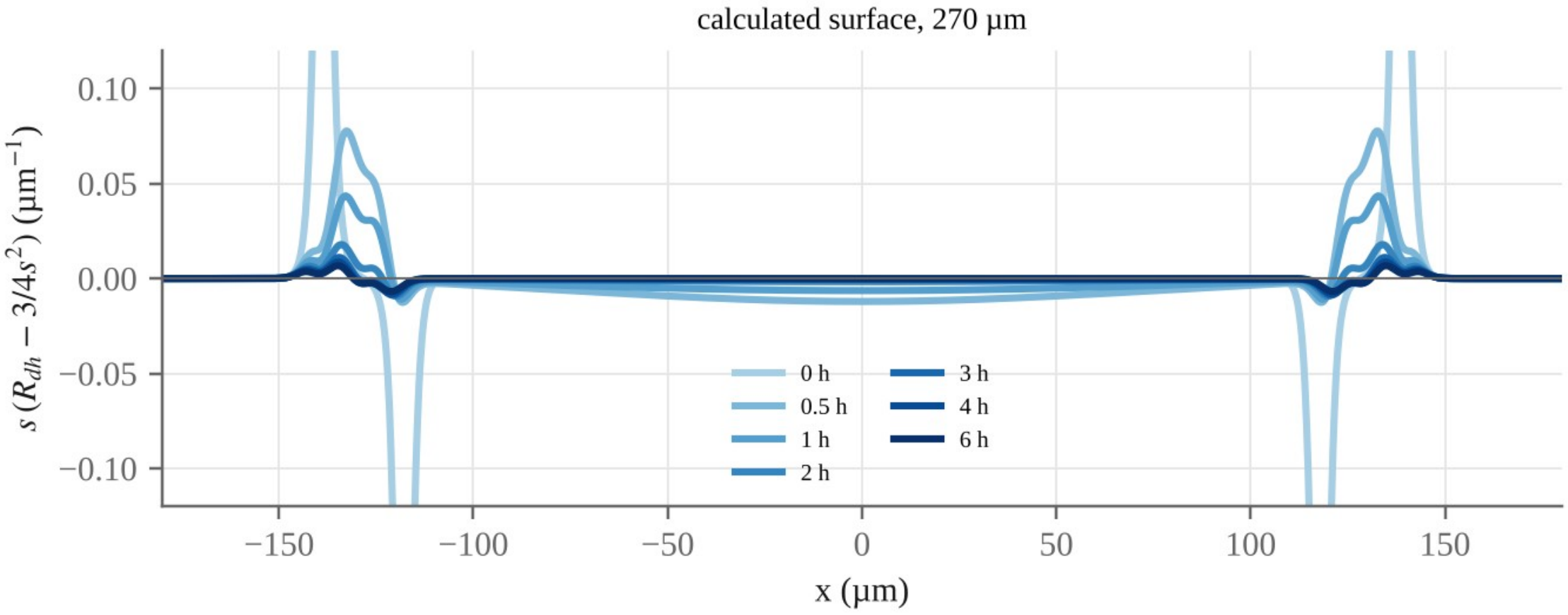

**Figure 12.** Scaled excess Ricci scalar $s(R_{dh} - 3/(4s^2))$ on the calculated surface of the 270 µm hydrogel cut.

### 4.7. Influence of the Ricci curvature on the healing rate

No profiles were measured, so that the role of curvature can only be examined in the calculation. During the first hour, the calculated local recovery is 94 % in the concave and 95 % in the convex regions of the initial surface. The curvature at the corners is removed rapidly where the damage gradient, and therefore the gradient term of Eq. (4), is largest, but the filling is otherwise nearly uniform. The closure time is governed by the distance between the walls rather than by the curvature of the initial surface.

## 5. Rapid healing of irregular scratches in vitrimer coatings

### 5.1. Experimental profiles

The third example concerns the rapid recovery of a scratch in a vitrimer coating, as investigated by Capets et al. (2024). The digitised cross-sections in Figure 13, obtained from the reported profilometric measurements at 0, 10, 20 and 60 s, reveal an irregular geometry: a main scratch 27.5 µm deep with steps on its right wall, and a shallow secondary groove near $x$ = 4 µm. Within 10 s the walls and the secondary groove have practically recovered, leaving a narrow residual trough 11.6 µm deep near $x$ = 20 µm, which decreases to 2.0 µm at 20 s and 0.2 µm at 60 s.

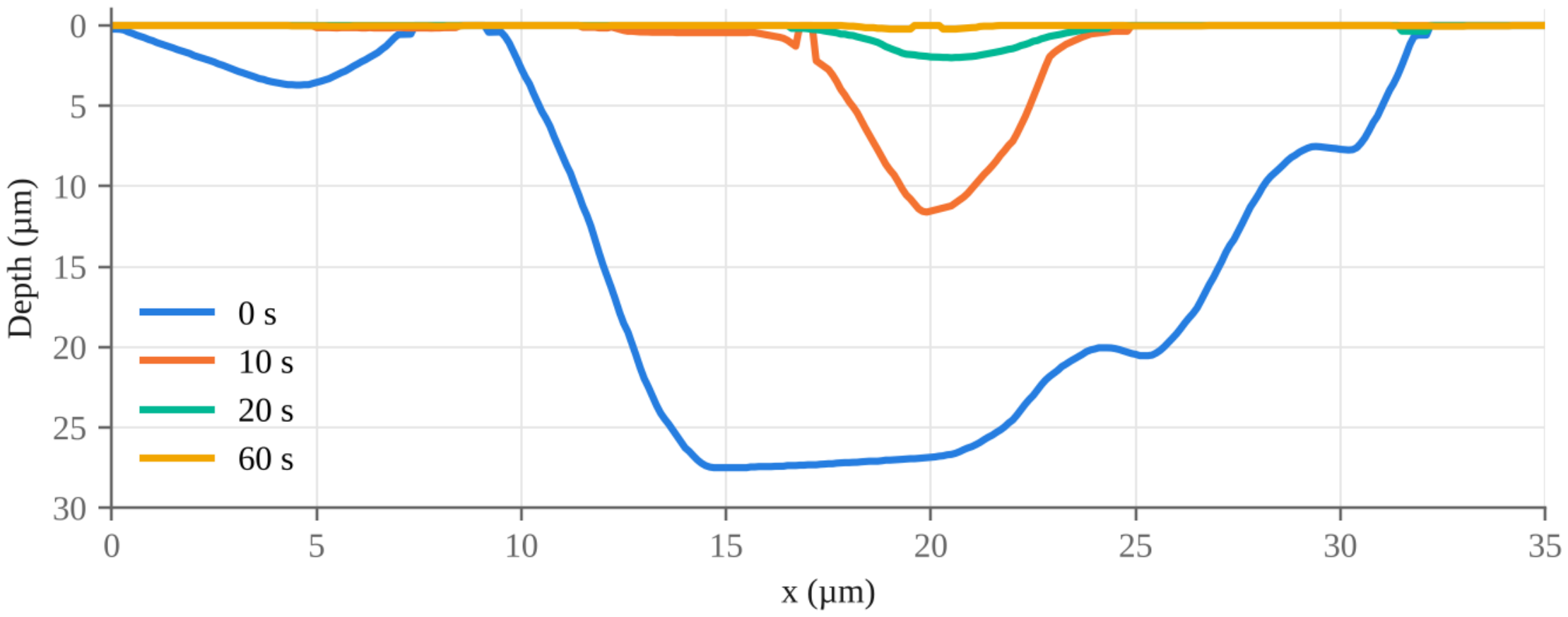

**Figure 13.** Digitised cross-sections of the irregular scratch at 0, 10, 20 and 60 s.

## 5.2. Fitted damage surface

The initial damage follows Eq. (9), with $p_0(x)$ given by the measured initial profile and $s = 0.3$ µm (Figure 14).

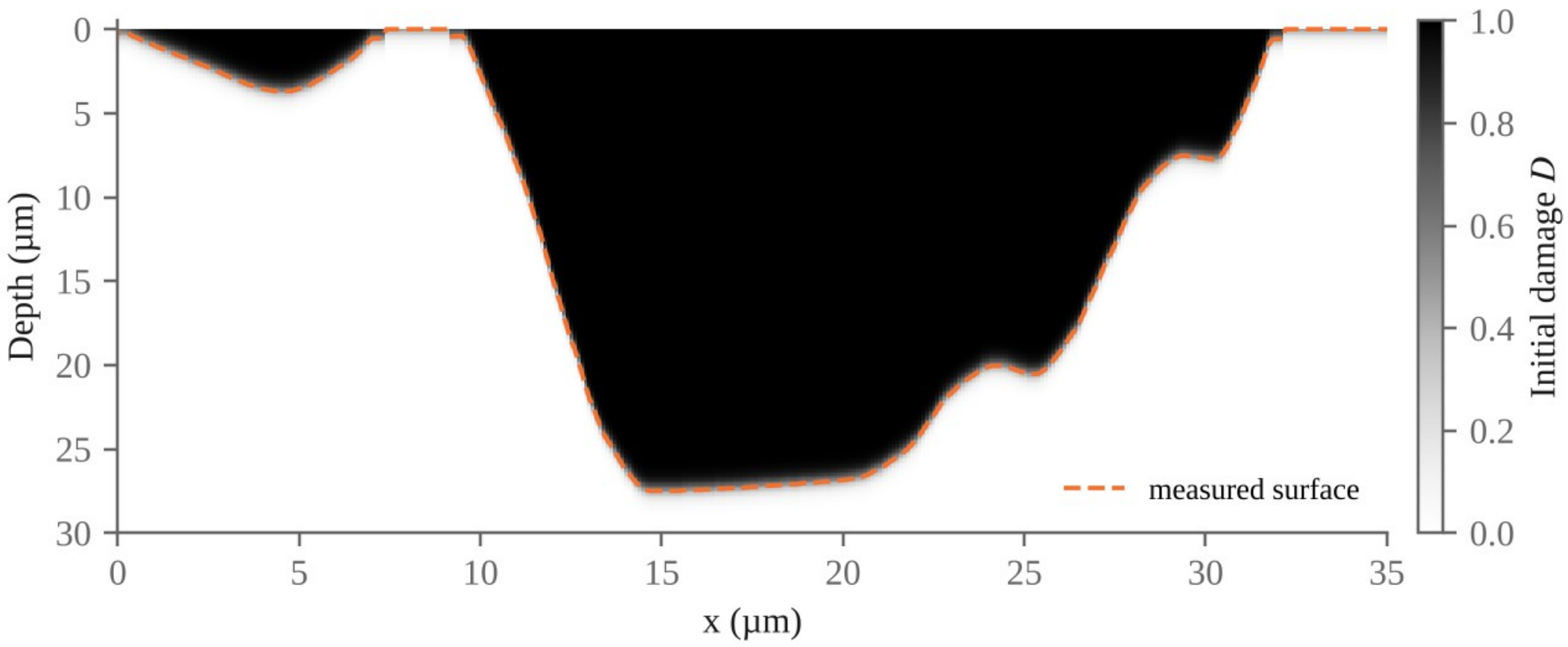

**Figure 14.** Initial damage field fitted to the vitrimer coating scratch, Eq. (9) with $s = 0.3$ µm; dashed: measured surface.

## 5.3. Progressive scratch surfaces

With $\tau_h = 5.5$ s and $l_R = 1$ µm, the calculated surfaces (Figure 15) become shallower while retaining the outline of the initial scratch. The maximum depth decreases from 27.3 µm to 18.0 µm at 2 s, 9.6 µm at 5 s, 3.5 µm at 10 s, 0.6 µm at 20 s and 0.1 µm at 60 s.

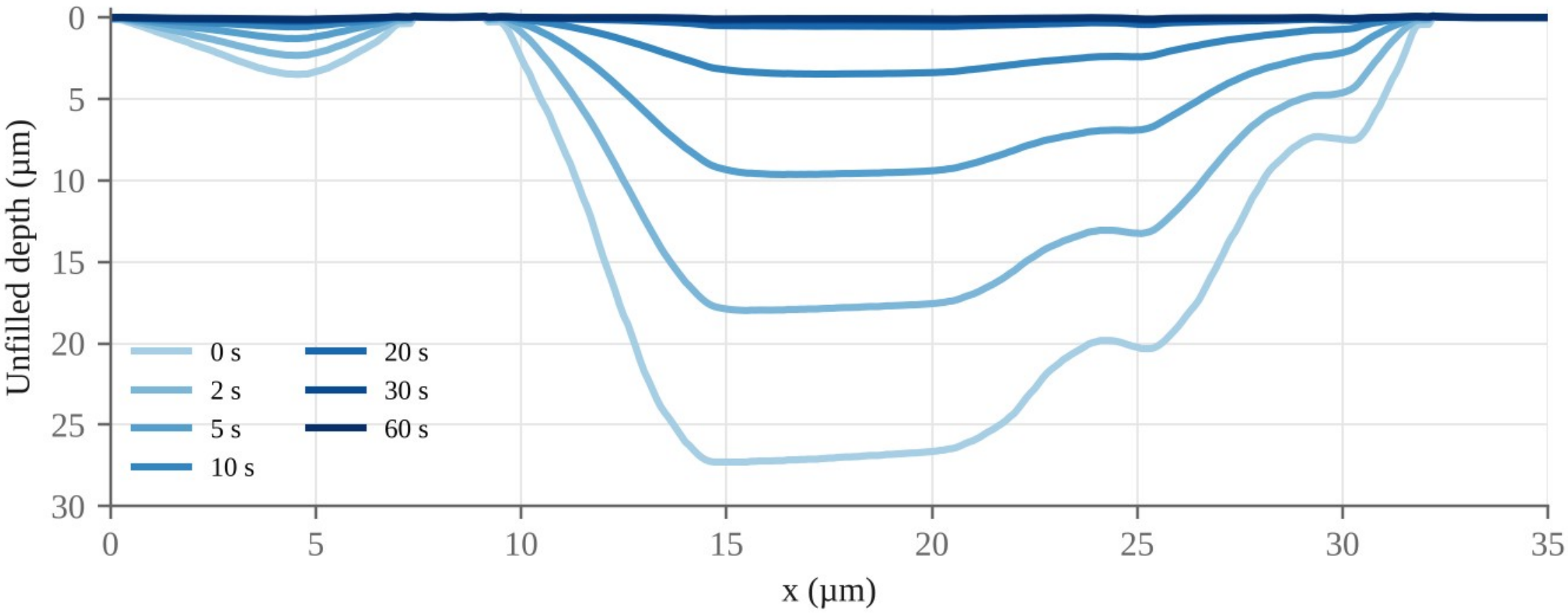

**Figure 15.** Calculated surfaces of the vitrimer coating scratch.

### 5.4. Comparison with experiment

The calculated and measured profiles are compared in Figure 16 and the residual cross-sectional areas in Figure 17. Starting from 432 $µm^2$, the calculated areas at 10, 20 and 60 s are 48.5, 8.2 and 1.4 $µm^2$, compared with 48.5, 8.5 and 0.7 $µm^2$ from the measured profiles; the timescale is fixed by the area at 10 s, so that the later two are predictions. At 10 s, the measured residual is concentrated in a narrow trough 11.6 µm deep, while the calculated residual is distributed as a depression 3.5 µm deep across the original width.

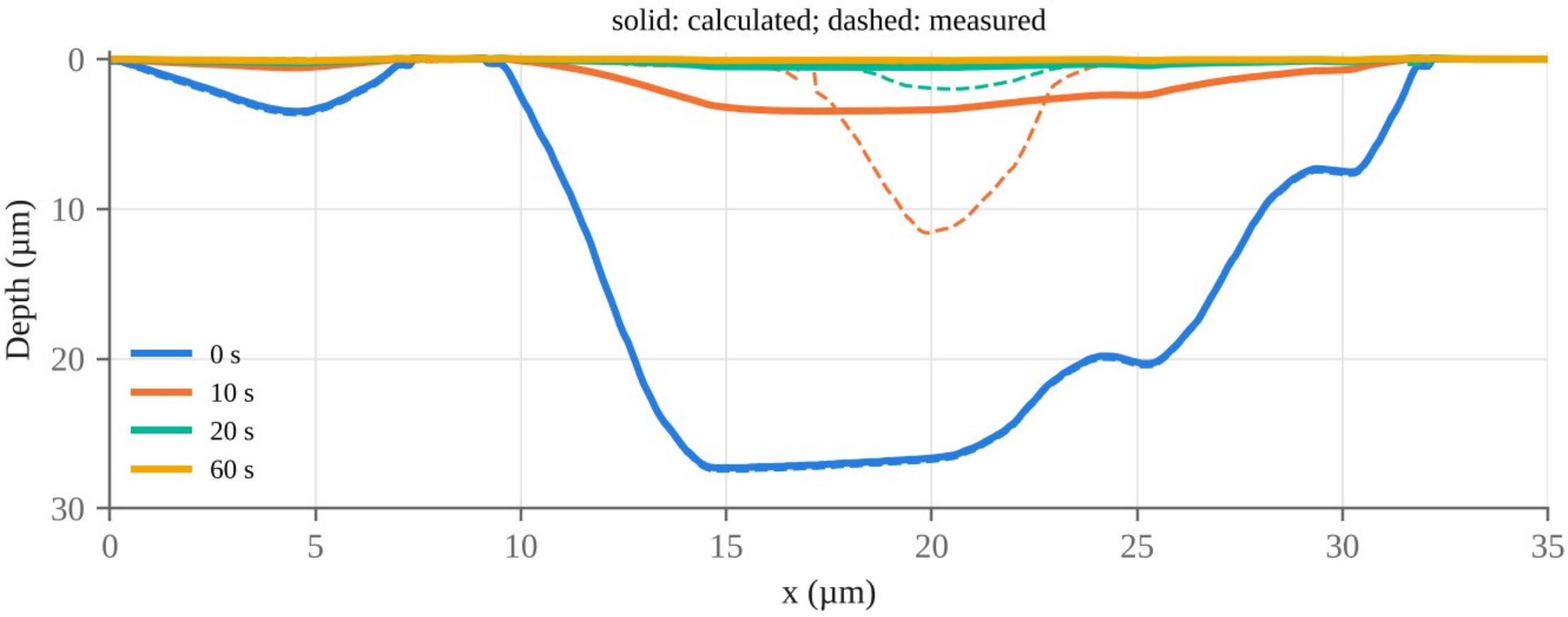

**Figure 16.** Calculated (solid) and measured (dashed) profiles of the vitrimer coating scratch at 0, 10, 20 and 60 s.

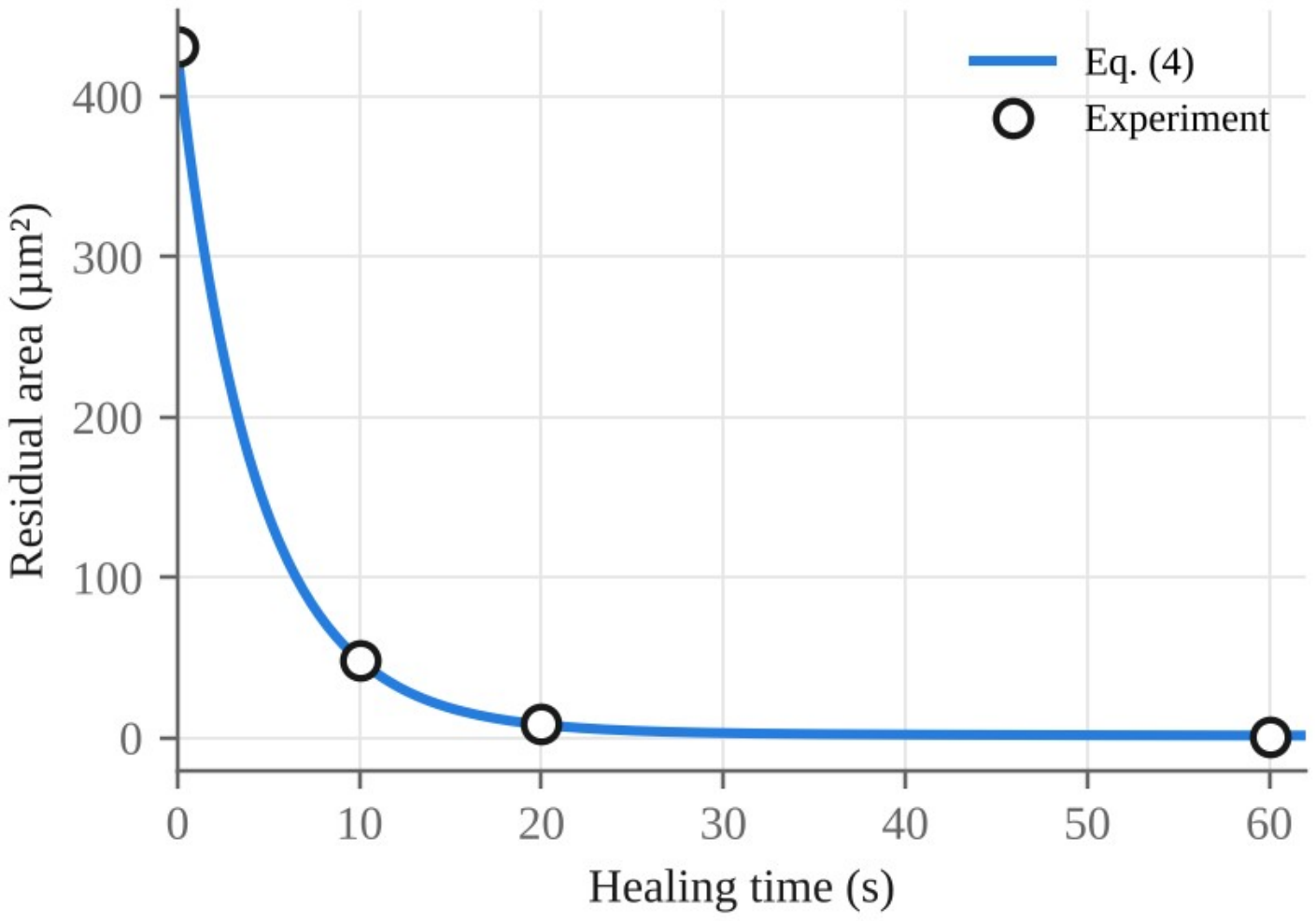

**Figure 17.** Residual cross-sectional scratch area as a function of healing time, compared with experiment.

As in the hydrogel example, the temperature dependence of the healing timescale is introduced through Eq. (14). The experimental comparison from Capets et al. represents a characteristic depth-recovery time, rather than a directly measured time to complete scratch closure. In the calculation, the maximum depth decreases to 1/e of its initial value at 0.87 $\tau_{\mathrm{h}}$, so that the depth-recovery time is proportional to the healing timescale. Figure 18 shows that recovery accelerates as the temperature increases; the experimental data are described by an activation energy of 48 kJ/mol.

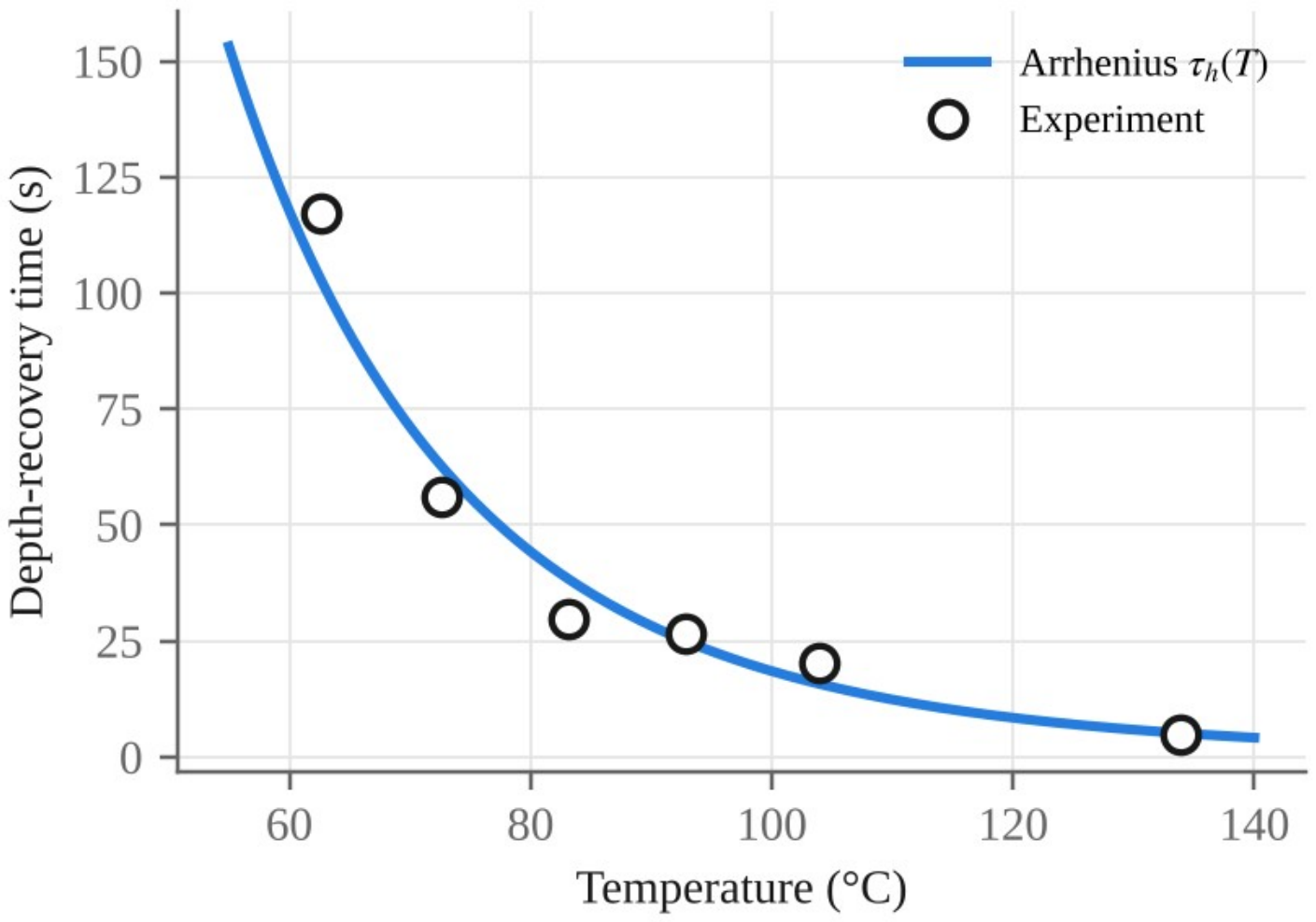

**Figure 18.** Characteristic depth-recovery time as a function of temperature, with the Arrhenius description and experimental markers.

### 5.5. Observations

The residual area is reproduced with a single timescale, and the later areas are predicted from the first. The area history is close to exponential and is reproduced equally well for healing lengths between 1 and 40 µm with a correspondingly adjusted timescale, so that the data determine a single timescale rather than $l_{\mathrm{R}}$ and $\tau_{\mathrm{h}}$ separately. In the measurements, the walls and the secondary groove recover almost completely within 10 s and the deepest part of the scratch recovers last, while the calculated depth decreases in proportion across the scratch.

### 5.6. Ricci curvature profiles

The Ricci curvature of the measured and calculated surfaces is shown in Figure 19. The initial surface carries alternating negative and positive values at its irregular features: negative in the secondary groove, at the bottom corner near $x$ = 15 µm and at the steps of the right wall, and positive at the convex edges between them. On the measured surface at 10 s, only a narrow negative minimum at the residual trough near $x$ = 20 µm remains, flanked by positive values at its edges, and it disappears by 60 s. On the calculated surface, all features decay together at their initial positions.

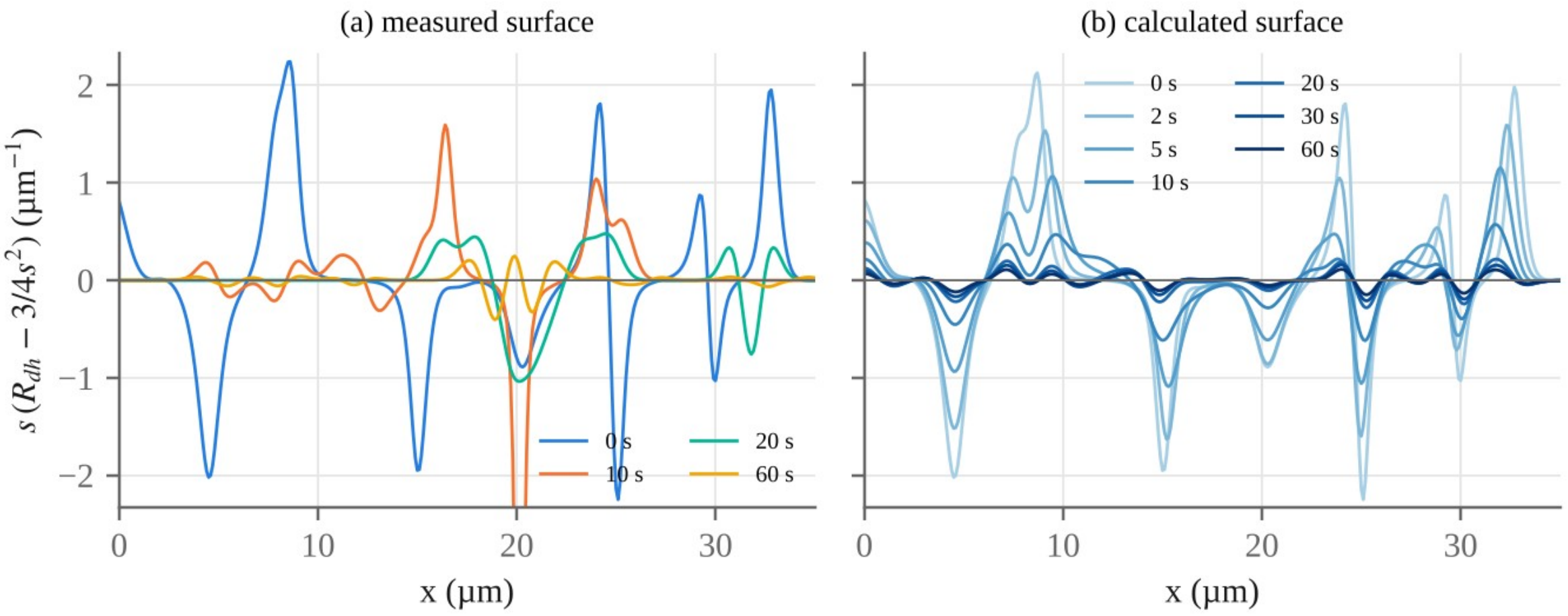

**Figure 19.** Scaled excess Ricci scalar $s(R_{\mathrm{dh}} - 3/(4s^2))$ on (a) the measured and (b) the calculated surfaces of the vitrimer coating scratch.

### 5.7. Influence of the Ricci curvature on the healing rate

For this rapidly healing scratch, the local healing rate depends only weakly on the initial Ricci curvature. Over the first 10 s, the measured local recovery is 89 % in the concave and 97 % in the convex regions of the initial surface, with a rank correlation of +0.15, and the calculated recovery is 87 % and 89 %, with +0.27. The recovery is so rapid that the order in which the features disappear is set by their depth rather than by their curvature: the shallow features recover first, and the deepest part of the scratch, which is not the most strongly curved, remains longest.

## 6. Dual-stage healing of dynamic PDMS vitrimer thin films

### 6.1. Experimental profiles

The fourth example concerns the scratches studied by Zarin et al. (2026) in dynamic PDMS vitrimer films, 500 to 700 nm thick, on a substrate. Atomic force microscopy provides complete cross-sections of each scratch at successive times. Scratches of 3, 6 and 8 µm width are considered here; the profiles digitised from the reported measurements are shown in Figure 20. The depth of the 3 µm scratch decreases to about one third of its initial value within 18 min. The 6 µm scratch shows the dual-stage response described by Zarin et al.: its depth remains nearly constant for the first 30 to 40 min and then decreases over the following hours. The 8 µm scratch shows no measurable recovery of depth over the 18 min of observation.

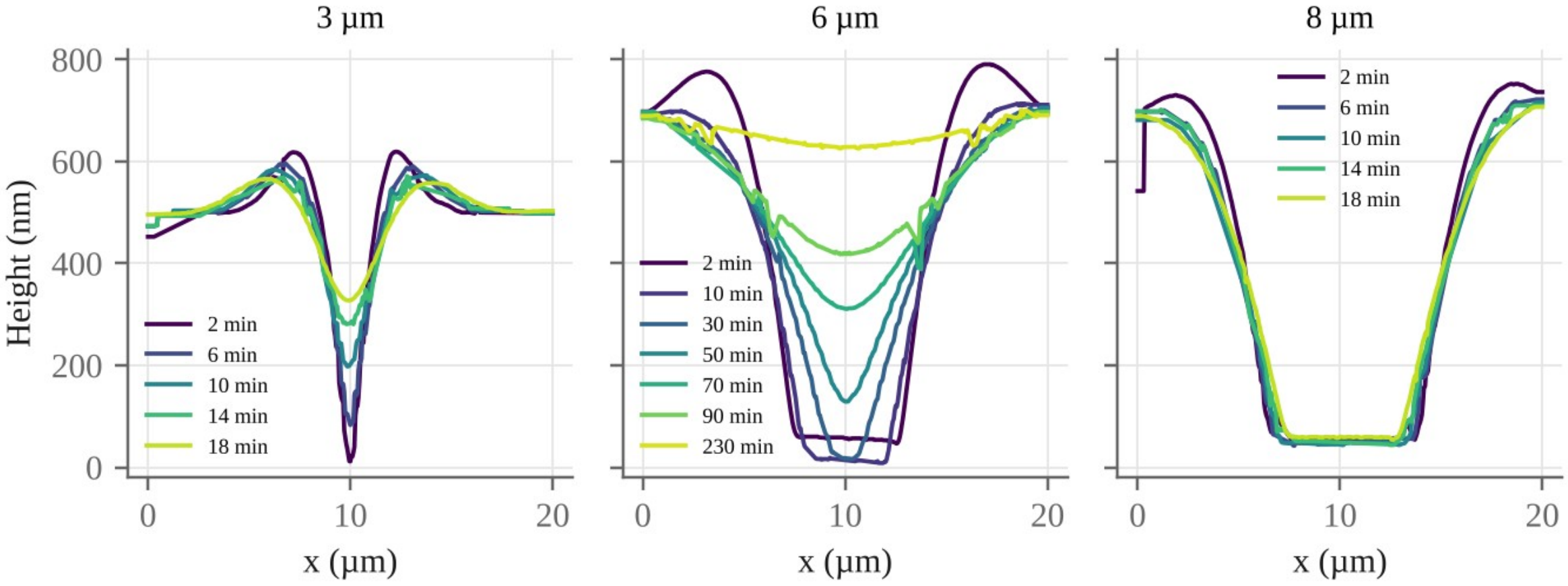

**Figure 20.** Digitised AFM cross-sections of the 3, 6 and 8 µm scratches in the PDMS vitrimer films at successive times.

## 6.2. Fitted damage surface

Since the scratch widths are several times larger than the film thickness $H$, the damage is described per column of the film. In the sense of continuum damage mechanics, the damage at a position $x$ is the fraction of the film thickness that is missing, and Eq. (6) then gives the unfilled depth directly:

$$D(x)=\frac{d_0(x)}{H}, d(x,t)=H\,D(x)\left(1-h(x,t)\right) \tag{15}$$

Here, $d_0(x)$ is the depth of the first measured profile below the far-field film surface, and Eq. (4) is solved along the film. The fitted damage, shown in Figure 21, reaches 0.92 to 0.98 at the bottom of the scratches. Material raised above the film surface at the edges of the scratch is not damage and is retained at its measured height.

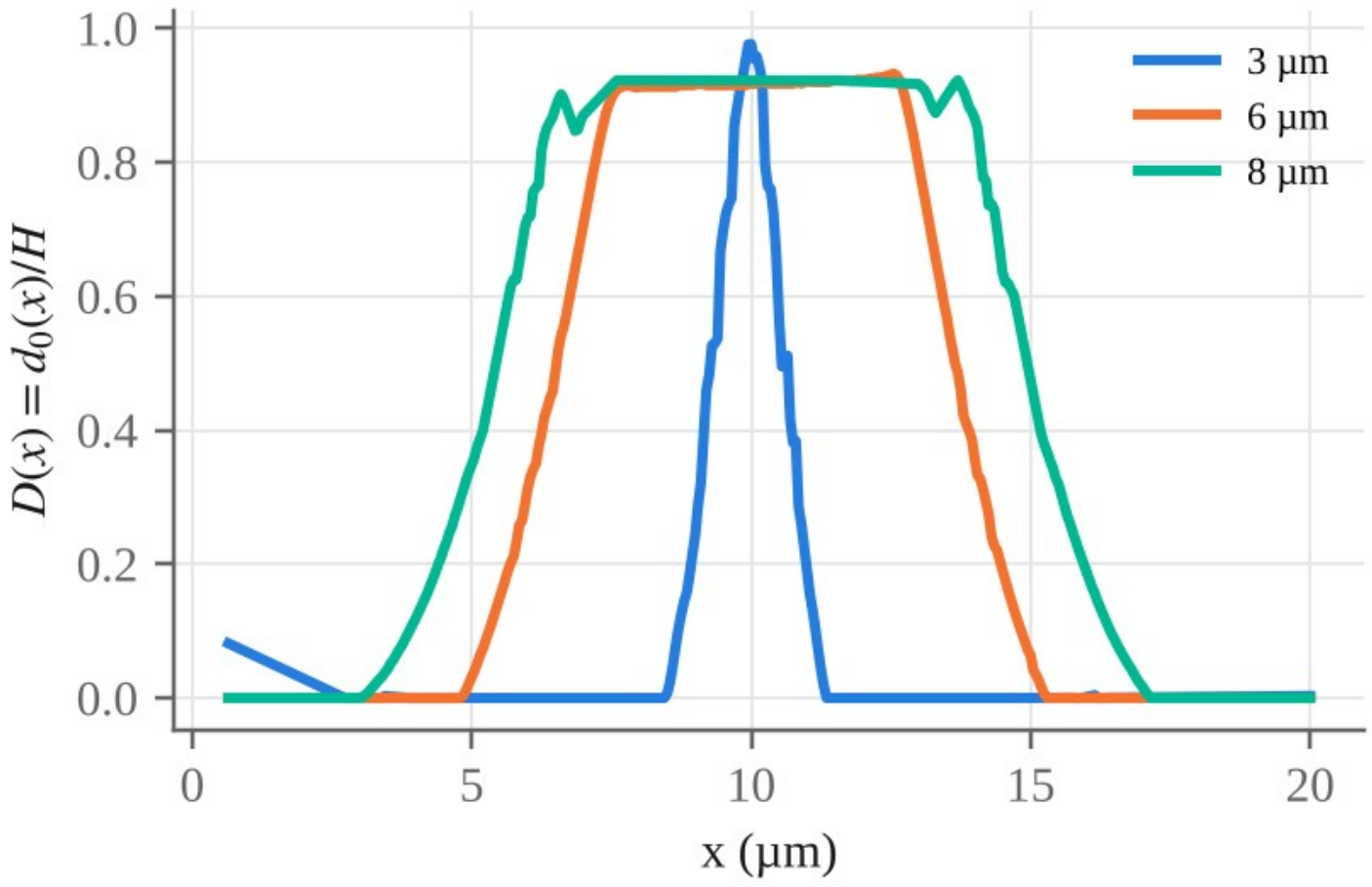

**Figure 21.** Column damage $D(x) = d_0(x)/H$ fitted to the first measured profiles.

## 6.3. Progressive scratch surfaces

A single parameter set is used for the three widths. The best agreement with all measured profiles is obtained when the spatial terms dominate, so that the response depends only on the effective diffusivity of Eq. (5), $\kappa = 0.126$ $µm^2/min$; the local term is then negligible. The calculated surfaces are shown in Figure 22. The 3 µm scratch fills rapidly from its narrow bottom, the 6 µm scratch fills slowly at first and then over the following hours, and the 8 µm scratch hardly changes within 18 min.

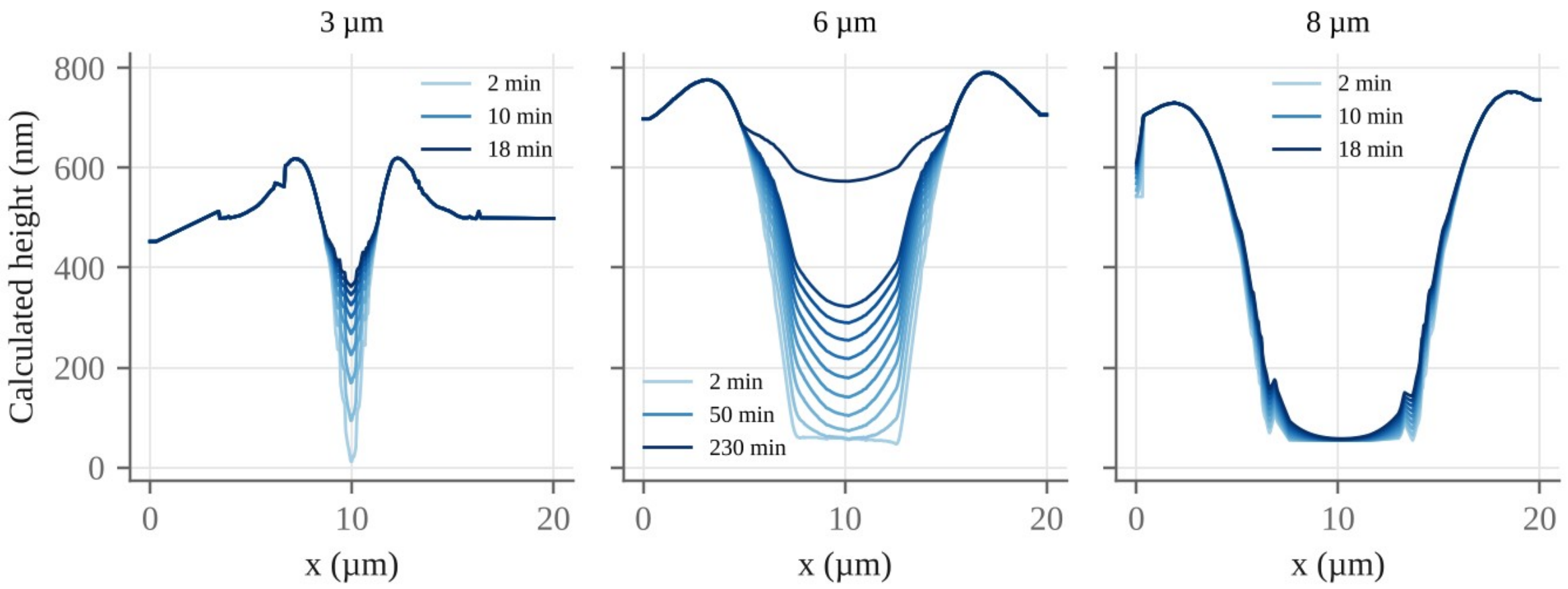

**Figure 22.** Calculated surfaces of the 3, 6 and 8 µm scratches with $\kappa$ = 0.126 $µm^2$/min.

### 6.4. Comparison with experiment

The calculated and measured profiles are compared in Figure 23. The root-mean-square difference between them, relative to the initial depth, is 8.4 %, 10.9 % and 7.2 % for the 3, 6 and 8 µm scratches, respectively. The evolution of the maximum depth (Figure 24) shows the effect of width directly. With the same diffusivity, the 3 µm scratch recovers to 28 % of its initial depth at 18 min (35 % in the experiment), the 8 µm scratch retains 99 % of its depth over the same period (100 % in the experiment), and the 6 µm scratch recovers to 18 % of its initial depth at 230 min (10 % in the experiment). The delayed onset of recovery of the 6 µm scratch is partly reproduced: its depth decreases slowly over the first 30 min before the faster stage. A local model calibrated with its own timescale ($\tau_h$ = 108 min) cannot distinguish the widths: it predicts 85 % of the initial depth for the 3 µm scratch and 87 % for the 8 µm scratch at 18 min (dotted lines in Figure 24).

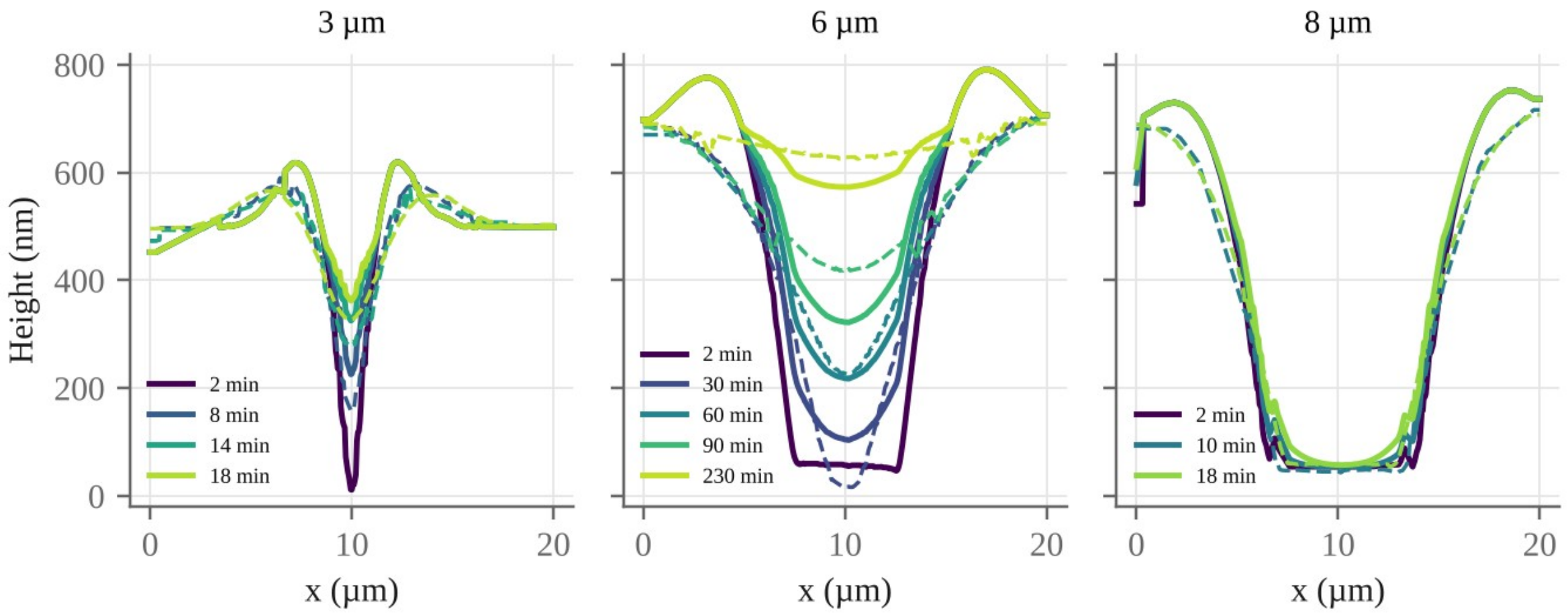

**Figure 23.** Calculated (solid) and measured (dashed) profiles of the 3, 6 and 8 µm scratches with a single effective diffusivity $\kappa$ = 0.126 $µm^2$/min.

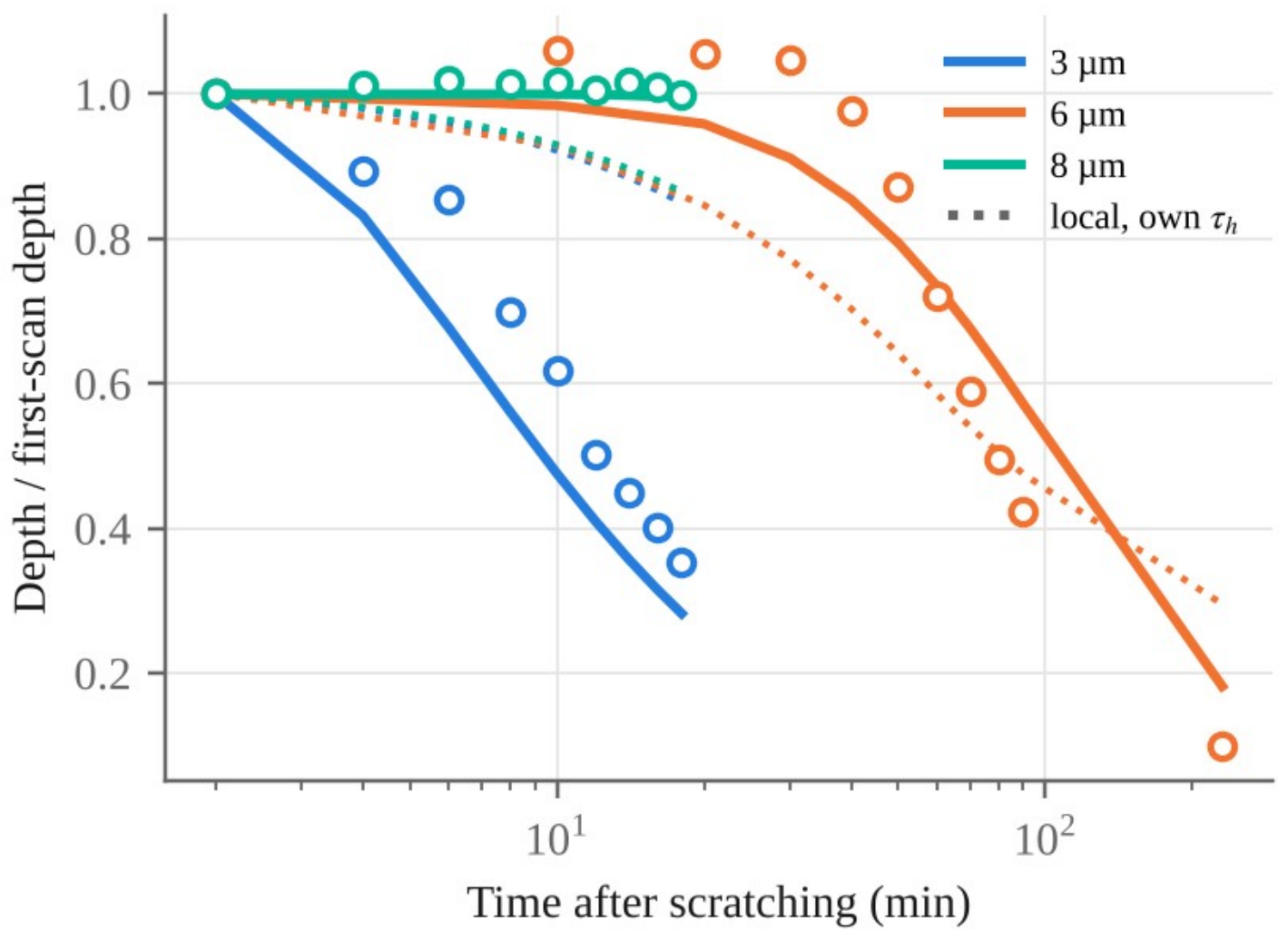

**Figure 24.** Maximum scratch depth relative to the first measurement. Solid: non-local model; dotted: local model with its own timescale; circles: experiment.

The diffusivity can also be calibrated on a single width and used to predict the others. Calibrated on the 6 µm scratch alone, $\kappa = 0.139$ $µm^2$/min, and the predicted profiles of the 3 and 8 µm scratches differ from the measured ones by 9.0 % and 7.4 % of their initial depth, close to the values obtained with the common diffusivity; the 3 µm scratch is predicted to recover to 26 % of its initial depth at 18 min (35 % in the experiment) and the 8 µm scratch to retain 99 % (100 %). The 6 µm scratch, which is observed over the longest period and over most of its recovery, determines the diffusivity best. Calibration on the 3 µm scratch alone gives $\kappa = 0.061$ $µm^2$/min, which predicts the 8 µm scratch equally well but under-predicts the late recovery of the 6 µm scratch, and the 8 µm scratch, which does not change during the observation, does not constrain $\kappa$. The diffusivity is therefore determined within approximately a factor of two by the available data.

## 6.5. Observations

As for the hydrogel, the width dependence arises from the spatial terms of Eq. (4) rather than from a geometry-dependent timescale, and two of the three widths are predicted from the third. The measured profiles also indicate where the filling material comes from. Within the 20 µm wide field of view, the missing volume of the 6 µm scratch decreases by 4.0 $µm^2$ per unit length between 10 and 230 min, after the material raised at its edges has already flattened, and the 3 µm scratch fills by 0.29 $µm^2$ per unit length while its raised edges supply approximately one third of this volume. The material filling the scratches is therefore drawn mainly from the surrounding film. This is consistent with the interpretation of the healing variable as the filling of the damaged volume by species diffusing from the surrounding material, with the effective diffusivity $\kappa$ setting the rate at which this filling spreads across the scratch.

## 6.6. Ricci curvature profiles

The Ricci curvature of the measured and calculated surfaces is shown in Figure 25 at the first, an intermediate and the last observation. For the 3 µm scratch, the excess is concentrated in a single minimum at the narrow bottom, which rises from $-1.59$ $µm^{-1}$ to $-0.61$ $µm^{-1}$ at 10 min and $-0.21$ $µm^{-1}$ at 18 min on the measured surface, and to $-0.70$ $µm^{-1}$ and $-0.39$ $µm^{-1}$ on the calculated one. The flat-bottomed 6 µm scratch initially carries two minima at its bottom corners and positive values at its upper edges. On the measured surface, the corner minima have disappeared by 50 min, leaving a single shallow minimum at the centre, and the surface is nearly flat at 230 min; on the calculated surface, the corner minima persist at 50 min and decrease more gradually. For the 8 µm scratch, the corner minima on both surfaces change little over 18 min.

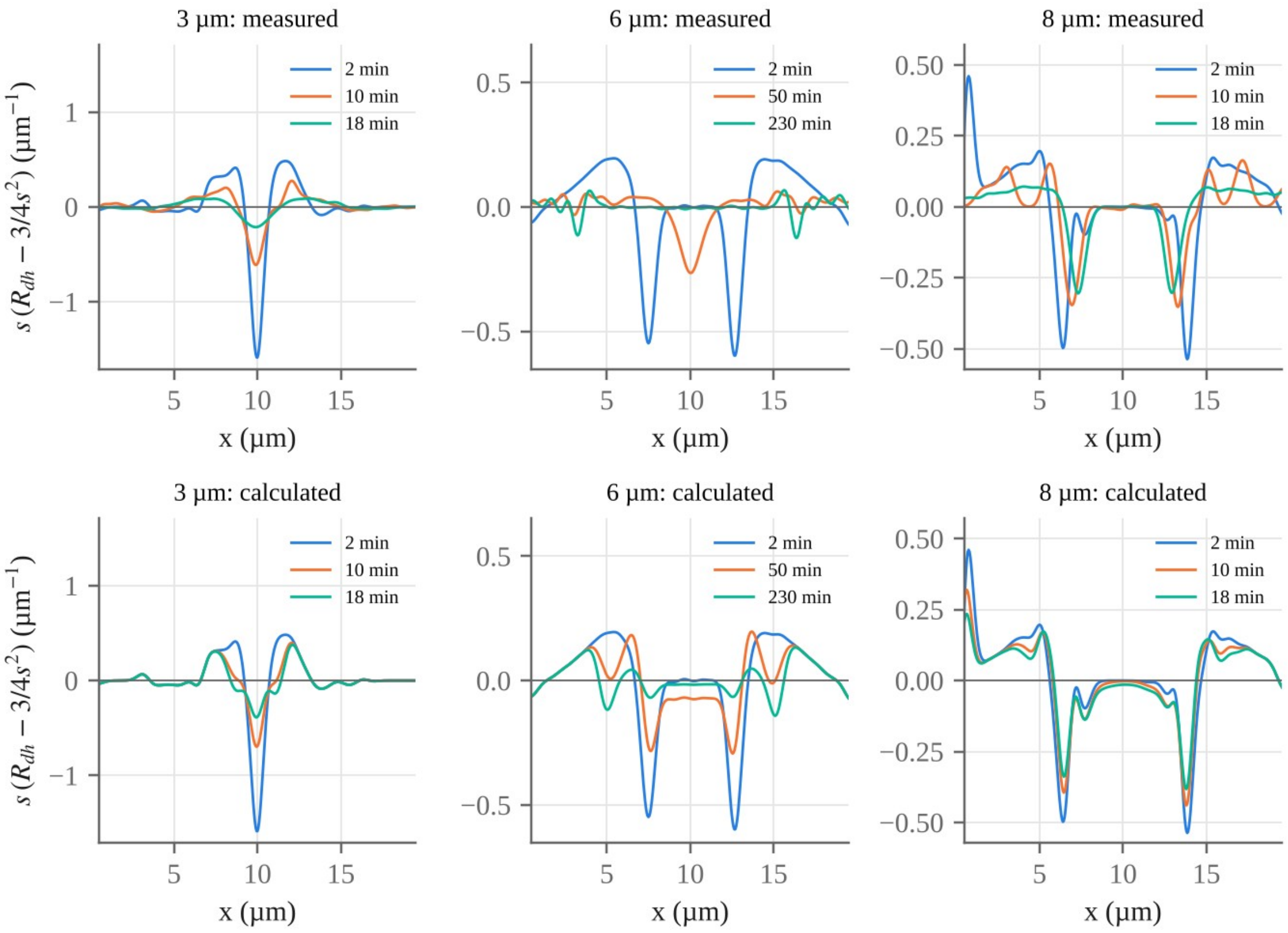

**Figure 25.** Scaled excess Ricci scalar $s(R_{\mathrm{dh}} - 3/(4s^2))$ on the measured (upper row) and calculated (lower row) surfaces of the 3, 6 and 8 µm scratches.

### 6.7. Influence of the Ricci curvature on the healing rate

The measured profiles show a clear influence of the Ricci curvature on the local healing rate. Over the first interval (2 to 4 min for the 3 and 8 µm scratches, 2 to 50 min for the 6 µm scratch), the regions where the initial excess is negative recover by 3 %, 41 % and 6 %, whereas the regions where it is positive, at the convex shoulders, lose material and deepen by 38 %, 28 % and 26 %; the rank correlations between the local recovery and the initial excess are −0.89, −0.92 and −0.58. Material is therefore moved from the convex parts of the surface, where the Ricci curvature is high, to the concave parts, where it is low, which is the behaviour of capillary levelling. In the calculation, the concave regions recover by 19 %, 37 % and 3 % and the convex regions by 11 %, 43 % and 2 %, with correlations of −0.49, +0.06 and −0.12. The calculation describes the width-dependent extent of filling, while the redistribution of material from the convex shoulders into the troughs is associated with transport along the gradient of the Ricci-based driving force (Section 7.3).

## 7. Comparison across the examples

### 7.1. Parameters

The parameters used in the four examples are listed in Table 2. The healing timescales range from seconds for the vitrimer coating to days for TPU, in accordance with the very different mobilities of the healing species, while the healing length is constrained only where the scratch width is varied.

**Table 2.** Parameters used in the four examples.

| Example | $\tau_h$ | $l_R$ | $s$ | Observable |
| --- | --- | --- | --- | --- |
| TPU (Hornat and Urban, 2020) | 54.5 days | 1 µm | 0.2 µm | Area recovery |
| Hydrogel (Wang et al., 2022), 30 °C | 59.8 h | 800 µm | 1.2 µm | Closure time |
| Vitrimer coating (Capets et al., 2024) | 5.5 s | 1 µm* | 0.3 µm | Residual area |
| PDMS vitrimer film (Zarin et al., 2026) | $\kappa = 0.126$ $µm^2$/min | | | Profiles |

*Not determined by the area data; values between 1 and 40 µm give equivalent agreement with an adjusted timescale.

### 7.2. Recovery of the scratch area

The central result of the comparisons is that the recovery of the scratch area is reproduced across materials whose healing times differ by six orders of magnitude, from seconds for the vitrimer coating to days for TPU (Table 3). With one healing timescale per material, the calculated area recovery of the TPU scratch, the residual area of the vitrimer coating at the two later times, the closure times of the three hydrogel cuts and the final area recovery of the 6 and 8 µm thin-film scratches agree with the measurements. These scratches differ widely in shape: a narrow groove with steep walls, an irregular profile with steps and a secondary groove, cuts through the whole thickness of a film and flat-bottomed troughs in films thinner than one micrometre.

This agreement is significant for three reasons. First, the area is the quantity that the healing variable represents directly: since $h$ describes the filling of the damaged volume, the depth integral of the residual damage is the prediction of the theory itself, and its agreement with the measured area tests the physical interpretation of the healing variable rather than a secondary feature of the response. Second, the area is an integral measure, insensitive to the resolution and digitisation of the measured profiles, and therefore the most reliable quantity that can be extracted from them. Third, in the present framework the residual damage defines the damaged metric, so that the recovered area is the recovered load-bearing material; the agreement therefore links the recovery of the surface with the recovery of mechanical integrity. This is achieved without any parameter specific to the shape of an individual scratch, whereas a local description would require a separately prescribed timescale for each width of the hydrogel cuts and the thin-film scratches.

For the 3 µm thin-film scratch, the calculated area recovery at 18 min exceeds the measured one. In this scratch, the convex shoulders lose material to the trough (Section 6.7), so that the net area within the field of view recovers less than the trough itself, while the calculated filling proceeds without such losses. The difference is therefore associated with the redistribution of material discussed in Section 7.3.

**Table 3.** Calculated and measured recovery of the scratch area.

| Example | Quantity | Calculated | Measured |
| --- | --- | --- | --- |
| TPU | Area recovery at 6 / 18 days | 12.8 / 33.7 % | 12.2 / 31.4 % |
| Vitrimer coating | Residual area at 10 / 20 / 60 s | 48.5 / 8.2 / 1.4 $µm^2$ | 48.5 / 8.5 / 0.7 $µm^2$ |
| Hydrogel, 180 / 270 / 360 µm | Closure time at 30 °C | 3.1 / 6.5 / 10.9 h | 3 / 5 / 12 h |
| PDMS film, 6 µm | Area recovery at 230 min | 84 % | 85 % |
| PDMS film, 8 µm | Area recovery at 18 min | 8 % | 0 % |
| PDMS film, 3 µm | Area recovery at 18 min | 62 % | 38 % |

### 7.3. Ricci curvature and the direction of recovery

The relation between the initial Ricci curvature of the surface and the local recovery is summarised in Table 4. In the TPU scratch and the three thin-film scratches, the measured recovery is fastest where the excess Ricci scalar is most negative, in the troughs, and slowest or negative at the convex shoulders; in the rapidly healing vitrimer coating, the relation is weak. This is the behaviour of a capillary pressure, which is low in a trough and high at a convex edge, and it is consistent with the analogy of Eq. (13) between the Ricci-based stress and the surface-tension stress of Eq. (12).

**Table 4.** Mean local recovery in the concave (negative excess) and convex (positive excess) regions of the initial surface, and rank correlation between the local recovery and the initial excess Ricci scalar.

| Example (interval) | Measured: concave / convex | Measured: correlation | Calculated: concave / convex | Calculated: correlation |
| --- | --- | --- | --- | --- |
| TPU (0–6 days) | 21 % / 4 % | −0.94 | 13 % / 13 % | +0.45 |
| Hydrogel, 270 µm (0–1 h) | – | – | 94 % / 95 % | −0.56 |
| Vitrimer coating (0–10 s) | 89 % / 97 % | +0.15 | 87 % / 89 % | +0.27 |
| PDMS film, 3 µm (2–4 min) | 3 % / −38 % | −0.89 | 19 % / 11 % | −0.49 |
| PDMS film, 6 µm (2–50 min) | 41 % / −28 % | −0.92 | 37 % / 43 % | +0.06 |
| PDMS film, 8 µm (2–4 min) | 6 % / −26 % | −0.58 | 3 % / 2 % | −0.12 |

In the calculations, the local rate of Eq. (4) is set by the damage, which is uniform within the scratch, and the spatial terms spread the filling across the damaged region. The driving force of Eq. (8) is largest at the maxima of the Ricci curvature, and the observed direction of recovery indicates that the healing species are transported down the gradients of this driving force, from regions of high to regions of low Ricci curvature. The present law describes the extent of recovery and its dependence on width and temperature; transport down the gradient of the Ricci-based driving force, in the manner of capillary levelling (Mullins, 1959), extends the description to the morphology of the recovering scratch.

## 8. Conclusions

This investigation of scratch healing illustrates how a geometrical representation of finite-width surface damage introduces the effect of damage shape into a continuum healing law. The damaged material manifold is characterised by a scaled metric reflecting the physical definitions of damage and healing, and its Ricci curvature characterises the energetic penalty associated with damage, with an analogy to surface energy and its relation to fracture energy. The framework of Das and Kumari (2026), applied here, gives an evolution equation accounting for both spatially local recovery and non-local interactions. Reading the healed state from the residual damage integrated over the depth of the scratch, consistent with the interpretation of the healing variable as the filling of the damaged volume, allows the calculated profiles to be compared directly with measured ones without a threshold parameter.

The principal outcome is that the recovery of the scratch area is matched across materials whose healing times range from seconds to days, with a single healing timescale for each material and without any parameter specific to the shape of an individual scratch. This holds for a steep-walled groove in a polyurethane, an irregular scratch in a vitrimer coating, through-thickness cuts of three widths in a hydrogel and scratches in sub-micrometre vitrimer films. Since the healing variable describes the filling of the damaged volume and the residual damage defines the damaged metric, the recovered area is both the quantity predicted directly by the theory and the recovered load-bearing material, so that this agreement supports the physical interpretation of the healing variable and connects surface healing with the recovery of mechanical integrity.

The main findings may be summarised as follows.

(i) The recovery of the scratch area is matched with one healing timescale per material for the TPU scratch, the vitrimer coating, the three hydrogel cuts and the 6 and 8 µm thin-film scratches, over healing times from seconds to days.

(ii) Wider scratches heal more slowly. The hydrogel cuts of 180, 270 and 360 µm close after approximately 3, 5 and 12 h, and the 3 µm thin-film scratch recovers within minutes while the 8 µm scratch shows no measurable recovery within 18 min. This dependence arises from the spatial terms of the evolution equation, with a healing timescale that does not depend on the geometry.

(iii) The effective diffusivity calibrated on the 6 µm thin-film scratch predicts the profiles of the 3 and 8 µm scratches within 9.0 % and 7.4 % of their initial depth.

(iv) Local laws, even with their own fitted timescales, do not reproduce the width dependence of the hydrogel and thin-film recovery. The non-local contribution is significant when the scratch width is comparable to the distance over which healing spreads, whereas for scratches much larger than $l_{\mathrm{R}}$, such as the TPU scratch, the local contribution dominates.

(v) An increase in temperature accelerates recovery through an Arrhenius healing timescale, with activation energies of 92.6 kJ/mol for the hydrogel and 48 kJ/mol for the vitrimer coating.

(vi) In the TPU and thin-film scratches, the measured recovery proceeds from the bottom of the scratch: it is fastest in the troughs, where the Ricci curvature is lowest, and slowest at the convex shoulders, which in the thin films lose material to the troughs. In the rapidly healing vitrimer coating, the walls and shallow features recover first.

(vii) On the scratch surface, the Ricci scalar separates into a contribution from the damage transition, a contribution from the slope of the surface and a contribution proportional to its physical curvature.

(viii) In the thin films, the material filling the scratches is drawn mainly from the surrounding film rather than only from the raised edges, consistent with the interpretation of the healing variable as filling by species diffusing from the surrounding material.

(ix) The delayed onset of recovery of the 6 µm thin-film scratch is partly reproduced by the non-local evolution.

(x) The term $2D\nabla D \cdot \nabla h$ of the divergence form would hasten the final stage of healing at the scratch edges; the measurements do not show this acceleration, and the term is omitted.

The Ricci-based driving force is the local Ricci scalar together with a non-negative gradient contribution. On the scratch surface, the Ricci scalar separates into a contribution from the damage transition and a contribution proportional to the physical curvature. The Ricci curvature profiles of the measured surfaces show that the scratches recover fastest where the Ricci curvature is lowest, in their troughs, and least at their convex shoulders, consistent with the analogy between the Ricci-based stress and a capillary pressure. The Ricci curvature thus provides a geometric measure that connects the morphology of damage with the direction of its recovery.

Compared with existing descriptions of scratch recovery, the present formulation combines several features within a single continuum law. Capillary levelling theories (Mullins, 1959; Orchard, 1963) and thin-film equations treat the free surface of a liquid-like layer and require small slopes or small amplitudes; here, the measured scratch of arbitrary shape and depth defines the damage field directly, including steep walls, irregular profiles and cuts through the whole thickness of a film, and the dependence on surface curvature is contained in the Ricci scalar. Finite element analyses of viscoelastic–viscoplastic groove recovery require the full constitutive history of the scratching process, whereas the present approach starts from the measured profile with two parameters. Molecular descriptions resolve the processes at the chain scale, whereas the present description operates at the scale of the experiments. Local continuum damage–healing models would require a timescale that depends on the geometry of each scratch, whereas here the dependence on width arises from the spatial terms of the evolution equation, with a healing timescale and length that are properties of the material. Moreover, the residual damage that defines the scratch surface also defines the damaged metric and hence the strain, area and volume measures of the material, so that the recovery of morphology and the recovery of mechanical integrity, including partial healing, are described by the same variable. The same two parameters describe several widths and, through the Arrhenius timescale, several temperatures, for a polyurethane, a hydrogel, a coating and a thin film.

Natural continuations of the work include fully three-dimensional simulations of non-prismatic scratches, the interaction of healing zones around local ridges and valleys, and transport of the healing species along the gradient of the Ricci-based driving force, which follows from the same energy and extends the description to the redistribution of material during recovery. The same motivation for incorporating spatial interactions applies to extrinsic as well as intrinsic healing.